\pdfoutput=1
\documentclass[journal=jctcce,manuscript=article,layout=twocolumn]{achemso}

\usepackage[T1]{fontenc}
\usepackage{amsmath,amssymb,bm}
\usepackage{booktabs}
\usepackage{graphicx}
\usepackage{microtype}
\usepackage{placeins}
\usepackage{hyperref}

\hypersetup{
  colorlinks=true,
  linkcolor=blue,
  citecolor=blue,
  urlcolor=blue
}

\newcommand*\dd{\,\mathrm{d}}
\newcommand*\xc{\mathrm{xc}}
\newcommand*\gks{\mathrm{gKS}}
\newcommand*\ks{\mathrm{KS}}
\newcommand*\lieb{\mathrm{L}}
\newcommand*\orb{\mathrm{orb}}
\newcommand*\tgt{\mathrm{t}}

\author{Yi Shi}
\affiliation[Peking University]
{State Key Laboratory for Artificial Microstructure and Mesoscopic Physics,
Frontier Science Center for Nano-optoelectronics, and School of Physics,
Peking University, Beijing 100871, People's Republic of China}

\author{Yi Yang}
\affiliation[Peking University]
{State Key Laboratory for Artificial Microstructure and Mesoscopic Physics,
Frontier Science Center for Nano-optoelectronics, and School of Physics,
Peking University, Beijing 100871, People's Republic of China}

\author{Xin-Zheng Li}
\email{xzli@pku.edu.cn}
\affiliation[Peking University]
{State Key Laboratory for Artificial Microstructure and Mesoscopic Physics,
Frontier Science Center for Nano-optoelectronics, and School of Physics,
Peking University, Beijing 100871, People's Republic of China}
\alsoaffiliation[IQM]
{Interdisciplinary Institute of Light-Element Quantum Materials,
Research Center for Light-Element Advanced Materials, and
Collaborative Innovation Center of Quantum Matter,
Peking University, Beijing 100871, People's Republic of China}
\alsoaffiliation[YDIO]
{Peking University Yangtze Delta Institute of Optoelectronics,
Nantong, Jiangsu 226010, People's Republic of China}

\title[Efficient Kohn--Sham Inversion for Solids]
  {Efficient Kohn--Sham Inversion for Solids}

\abbreviations{DFT, KS, gKS, xc, PAW, PDE-CO, LDA, PBE, SCAN, HSE06, FFT, L-BFGS-B, FM, AFM, MAE}

\begin{document}

\begin{abstract}
We develop an efficient variational Kohn--Sham (KS) inversion method for solids
within the projector augmented-wave (PAW) formalism. By maximizing the Wu--Yang
functional around a fixed reference potential, the method couples the smooth
and one-center PAW potentials through a single grid-based correction with exact
gradients. With high-wavevector regularization and standard quasi-Newton
optimization, the formulation converges rapidly for both nonmagnetic and
spin-polarized crystals. Benchmark
calculations are performed for bulk Si, MgO, Al, ferromagnetic Ni, and
antiferromagnetic NiO using target densities from diverse exchange--correlation
(xc) functionals. The resulting inversions accurately recover all-electron
densities, local xc potentials, variational kinetic energies, KS band
structures, and xc derivative discontinuities.
\end{abstract}

\section{Introduction}

Kohn--Sham (KS) density functional theory (DFT)~\cite{Hohenberg1964,Kohn1965}
maps an interacting many-electron system onto an auxiliary system of
noninteracting electrons moving in a local effective potential
$v_s(\mathbf{r})$ that reproduces the ground-state electron density
$n(\mathbf{r})$. While forward KS-DFT determines $n(\mathbf{r})$ from a given
exchange--correlation (xc) approximation, the inverse KS problem addresses the
reverse mapping: given a target electron density $n^{\tgt}(\mathbf{r})$, find
the local potential $v_s(\mathbf{r})$, unique up to an additive constant, whose
noninteracting ground state reproduces
$n^{\tgt}(\mathbf{r})$~\cite{Lieb1983,Zhao1994,Wu2003,Jensen2018,Shi2021}.
Solving this inverse problem has several important applications in electronic
structure theory. It enables the direct analysis of xc potentials, the
evaluation of the noninteracting kinetic energy functional $T_s[n]$ without
prior knowledge of the orbitals~\cite{Lieb1983,Wu2003}, the construction of
embedding potentials in density-based quantum embedding
theories~\cite{Elliott2010,Huang2011,Nafziger2014,Shi2025}, and the diagnosis
of band-gap opening in solids by quantifying how much of the gap improvement in
generalized KS (gKS) functionals originates from the local KS potential versus
the xc derivative discontinuity
$\Delta_{\xc}$~\cite{Perdew1983,Sham1983,Seidl1996,Perdew2017}.

For isolated atoms and molecules, inverse KS algorithms are well established,
encompassing penalty-function approaches such as the Zhao--Morrison--Parr
method~\cite{Zhao1994}, direct maximization of the Wu--Yang
functional~\cite{Wu2003}, and partial differential equation constrained
optimization (PDE-CO) on finite-element or basis-set
representations~\cite{Jensen2018,Kanungo2019,Shi2021}. As emphasized in recent
analyses~\cite{Jensen2018,Shi2021}, numerical density inversion on finite
discretizations is sensitive to high-frequency modes: as small density
perturbations correspond to large high-wavevector potential variations,
accurate $v_s(\mathbf{r})$ reconstructions require matching the potential
representation to the underlying density discretization.

Extending KS inversion from molecules to solids has attracted growing attention
only recently. Within plane-wave pseudopotential frameworks, Hollins
\latin{et al.}~\cite{Hollins2017} and Ravindran \latin{et al.}~\cite{Ravindran2025}
minimized the Coulomb energy of the density residual to extract local xc
potentials for semiconductors and transition-metal monoxides, showing that
local multiplicative potentials account for a substantial fraction of the
band-gap opening. From a mathematical perspective, Herbst \latin{et al.}~\cite{Herbst2025}
formulated periodic KS inversion via Moreau--Yosida regularization in
homogeneous Sobolev spaces, establishing error bounds for norm-conserving
plane-wave calculations of bulk insulators.

In practical solid-state calculations, however, the projector augmented-wave
(PAW) method~\cite{Blochl1994,Kresse1999} is widely preferred over
norm-conserving pseudopotentials because it recovers all-electron wavefunctions
and densities at modest plane-wave cutoffs. Formulating KS inversion in
the PAW framework introduces three numerical challenges beyond norm-conserving
pseudopotentials:
\begin{enumerate}
\item \emph{Dual-space potential consistency:} In PAW, a local potential enters
the Hamiltonian both as a smooth field on the real-space grid and through
one-center matrix elements $\Delta H_{\sigma i_1 i_2}^a$ inside each
augmentation sphere. Updating these components independently can introduce
sphere-boundary mismatch and residual nonlocal contributions through the PAW
projectors, so a key challenge is to couple both representations consistently
while preserving exact discrete agreement between the objective and its
gradient.
\item \emph{Ill-posedness inside augmentation spheres:} Because the static
density--potential response decays rapidly at large reciprocal-lattice vectors
$\mathbf{G}$ and the PAW one-center density is spanned by a finite set of
partial waves, short-wavelength potential modes inside $\Omega_a$ are only
weakly constrained by the target density and readily develop spurious
oscillations.
\item \emph{Computational cost in magnetic and multi-atom solids:} Extending
inversion to solids with dense Brillouin-zone meshes and multi-atom magnetic
unit cells makes each optimization step expensive, particularly for
formulations that require solving linear-response or adjoint equations at every
iteration.
\end{enumerate}

In this work, we address these challenges through a variational PAW KS
inversion method based on maximizing the Wu--Yang
functional~\cite{Lieb1983,Wu2003}. In this formulation, the gradient with
respect to the trial potential is simply the density difference between the
trial and target states, obtained directly from fixed-potential KS eigensolves
without linear-response or adjoint equations. Moreover, maximizing the Wu--Yang
functional directly evaluates the noninteracting kinetic energy
$T_s[n^{\tgt}]$ via Lieb's variational principle, maintaining high accuracy
even when small density residuals remain, which is essential for density
functional embedding. To enforce dual-space consistency, we add a single
fine-grid potential correction to a fixed reference potential and map it into
the augmentation spheres via twice continuously differentiable ($C^2$) cubic
B-spline interpolation with an exact discrete adjoint. Combining this
representation with a Sobolev regularization term that selectively damps
high-wavevector modes inside $\Omega_a$ suppresses intra-sphere oscillations
while leaving the interstitial potential undistorted, allowing standard
quasi-Newton optimization to converge reliably. In a concurrent preprint,
Dabbaghi \latin{et al.}~\cite{Dabbaghi2026} formulated PAW KS inversion for
molecules and solids via regularized PDE-CO, updating the smooth and
one-center potential components separately with sphere-boundary matching
constraints and adjoint linear solves. In contrast, the present variational
Wu--Yang formulation couples both representations through a single fine-grid
potential correction, requires only standard forward KS eigensolves, and
directly provides the variational noninteracting kinetic energy.

We benchmark this PAW inversion method on five representative solids spanning
covalent, ionic, metallic, and magnetic crystals: diamond Si, rocksalt MgO,
face-centered cubic (fcc) Al, ferromagnetic (FM) fcc Ni, and antiferromagnetic
(AFM-II) NiO, using target densities from the semilocal
Perdew--Burke--Ernzerhof (PBE)~\cite{Perdew1996}, meta-GGA strongly constrained
and appropriately normed (SCAN)~\cite{Sun2015}, and screened-hybrid
Heyd--Scuseria--Ernzerhof (HSE06)~\cite{Heyd2003,Krukau2006} functionals. The
remainder of the paper is organized as follows. Section~\ref{sec:theory}
formulates the dual-space PAW potential representation with $C^2$ cubic
B-spline interpolation, the Wu--Yang functional and variational kinetic-energy
evaluation, and the high-wavevector Sobolev regularization. Section~\ref{sec:comp}
summarizes the computational details and numerical parameters.
Section~\ref{sec:results} presents the benchmark results, covering convergence
and known-potential validation, reconstructed all-electron xc potentials, gKS
band-gap decomposition and variational kinetic and free energies, and the
effect of high-wavevector regularization. Finally,
Section~\ref{sec:conclusions} concludes with a summary and outlook.

\section{Theory and Methodology}
\label{sec:theory}

\subsection{Potential Representation in the PAW Formalism}

In the PAW formalism~\cite{Blochl1994,Mortensen2005,Mortensen2024}, the
all-electron spin density $n_{\sigma}(\mathbf{r})$ is decomposed into a smooth
pseudo-density $\tilde{n}_{\sigma}(\mathbf{r})$ and one-center corrections
within augmentation spheres $\Omega_a$ at atomic positions $\mathbf{R}^a$:
\begin{equation}
\begin{aligned}
  n_{\sigma}(\mathbf{r})
  &= \tilde{n}_{\sigma}(\mathbf{r}) \\
  &\quad + \sum_{a} \bigl[
      n_{\sigma}^{a}(\mathbf{r} - \mathbf{R}^{a})
    - \tilde{n}_{\sigma}^{a}(\mathbf{r} - \mathbf{R}^{a})
    \bigr],
\end{aligned}
  \label{eq:paw_density}
\end{equation}
where $n_{\sigma}^a$ and $\tilde{n}_{\sigma}^a$ are expanded in all-electron
and pseudo partial waves $\phi_i^a$ and $\tilde{\phi}_i^a$ [$i \equiv
(n,\ell,m)$]:
\begin{align}
  n_{\sigma}^{a}(\mathbf{r})
  &= \sum_{i_1 i_2} D_{\sigma i_1 i_2}^{a}\,
     \phi_{i_1}^{a}(\mathbf{r})\phi_{i_2}^{a}(\mathbf{r})
   + n_{c,\sigma}^{a}(r),
  \label{eq:paw_na} \\
  \tilde{n}_{\sigma}^{a}(\mathbf{r})
  &= \sum_{i_1 i_2} D_{\sigma i_1 i_2}^{a}\,
     \tilde{\phi}_{i_1}^{a}(\mathbf{r})\tilde{\phi}_{i_2}^{a}(\mathbf{r})
   + \tilde{n}_{c,\sigma}^{a}(r),
  \label{eq:paw_nta}
\end{align}
and the atomic spin-density matrix is
\begin{equation}
  D_{\sigma i_1 i_2}^{a}
  = \sum_{\mathbf{k}n} w_{\mathbf{k}} f_{\sigma\mathbf{k}n}
    \langle \tilde{\psi}_{\sigma\mathbf{k}n} | \tilde{p}_{i_1}^{a} \rangle
    \langle \tilde{p}_{i_2}^{a} | \tilde{\psi}_{\sigma\mathbf{k}n} \rangle,
  \label{eq:paw_D}
\end{equation}
with Brillouin-zone weights $w_{\mathbf{k}}$, occupations $f_{\sigma\mathbf{k}n}$,
projector functions $\tilde{p}_i^a$, and pseudo-wavefunctions
$\tilde{\psi}_{\sigma\mathbf{k}n}$ satisfying
$\langle \tilde{\psi}_{\sigma\mathbf{k}n} | \hat{O} |
\tilde{\psi}_{\sigma\mathbf{k}n'} \rangle = \delta_{n n'}$. Here
$\hat{O} = 1 + \sum_a \sum_{i_1 i_2} |\tilde{p}_{i_1}^a\rangle
\Delta O_{i_1 i_2}^a \langle \tilde{p}_{i_2}^a|$ is the PAW overlap operator
with
$\Delta O_{i_1 i_2}^a = \int [\phi_{i_1}^a(\mathbf{r})\phi_{i_2}^a(\mathbf{r})
- \tilde{\phi}_{i_1}^a(\mathbf{r})\tilde{\phi}_{i_2}^a(\mathbf{r})]\,\dd\mathbf{r}$.
The terms $n_{c,\sigma}^a$ and $\tilde{n}_{c,\sigma}^a$ are the frozen core
spin densities, and $\tilde{n}_{\sigma}(\mathbf{r}) = \tilde{n}_{v,\sigma}(\mathbf{r})
+ \sum_a \tilde{n}_{c,\sigma}^a(|\mathbf{r} - \mathbf{R}^a|)$, where
$\tilde{n}_{v,\sigma}(\mathbf{r}) = \sum_{\mathbf{k}n} w_{\mathbf{k}}
f_{\sigma\mathbf{k}n} |\tilde{\psi}_{\sigma\mathbf{k}n}(\mathbf{r})|^2$ is the
smooth valence density on the coarse wavefunction grid. Since the frozen core
densities are fixed by the PAW dataset, the valence density is uniquely
determined by $\{\tilde{n}_{v,\sigma}, D_{\sigma}^a\}$.

In the Wu--Yang formulation for molecules~\cite{Wu2003}, the trial potential
is decomposed as $v_s(\mathbf{r}) = v_0(\mathbf{r}) + \Delta v(\mathbf{r})$,
where a fixed guiding potential $v_0(\mathbf{r})$~\cite{Wu2003,Shi2021}
accounts for the nuclear Coulomb attraction and atomic core structure so that
only the residual correction $\Delta v(\mathbf{r})$ is optimized. Generalizing
this construction to the PAW formalism, we introduce a fixed reference
Hamiltonian $\hat{H}_0$, with smooth potential
$\tilde{v}_{\sigma}^{0}(\mathbf{r})$ on the coarse wavefunction grid and
one-center matrices $\Delta H_{\sigma i_1 i_2}^{a,0}$, allowing the residual
potential correction $u_{\sigma}(\mathbf{r})$ to be represented accurately at
modest plane-wave cutoffs. When the target valence density is available in PAW
form $\{\tilde{n}_{v,\sigma}^{\tgt}, D_{\sigma}^{a,\tgt}\}$, $\hat{H}_0$ is
obtained by evaluating a local-density approximation (LDA)~\cite{Perdew1992}
or PBE potential once on that density without self-consistent iteration;
for an external all-electron density, a converged self-consistent PAW LDA or
PBE Hamiltonian for the same crystal serves as $\hat{H}_0$. The residual
potential correction $u_{\sigma}(\mathbf{r})$ is represented on
the $N_1 \times N_2 \times N_3$ fine real-space grid with volume element
$\Delta V$ and incorporated consistently into both the smooth and one-center
terms of the trial PAW Hamiltonian:
\begin{equation}
\begin{aligned}
  \hat{H}_{\sigma}[u]
  &= -\frac{1}{2}\nabla^2 + \tilde{v}_{\sigma}(\mathbf{r}) \\
  &\quad + \sum_{a} \sum_{i_1 i_2}
    |\tilde{p}_{i_1}^{a}\rangle
    \Delta H_{\sigma i_1 i_2}^{a}
    \langle \tilde{p}_{i_2}^{a}|,
\end{aligned}
  \label{eq:paw_ham}
\end{equation}
where
\begin{align}
  \tilde{v}_{\sigma}(\mathbf{r})
  &= \tilde{v}_{\sigma}^{0}(\mathbf{r}) + (\mathcal{R} u_{\sigma})(\mathbf{r}),
  \label{eq:veff_smooth} \\
  \Delta H_{\sigma i_1 i_2}^{a}
  &= \Delta H_{\sigma i_1 i_2}^{a,0} + (\mathcal{M}_a u_{\sigma})_{i_1 i_2}.
  \label{eq:veff_onsite}
\end{align}
In the PAW implementation used in this work~\cite{Mortensen2005},
pseudo-wavefunctions are represented on a coarse grid whereas densities and
potentials are represented on a finer grid. The fine-to-coarse restriction operator
$\mathcal{R}$~\cite{Boyd2001} transfers $u_{\sigma}$ from the fine
grid to the coarse grid by truncating its discrete Fourier expansion to the
coarse-grid wavevectors, and is the exact discrete transpose of zero-padded
Fourier interpolation $\mathcal{R}^\top$ from the coarse grid to the fine grid.
Inside augmentation sphere $\Omega_a$, the one-center operator $\mathcal{M}_a$
discretizes the integral of $u_{\sigma}$ against the partial-wave density
differences:
\begin{equation}
\begin{aligned}
  &(\mathcal{M}_a u_{\sigma})_{i_1 i_2} \\
  &= \int_{\Omega_a}
     \bigl[\phi_{i_1}^{a}(\mathbf{r})\phi_{i_2}^{a}(\mathbf{r})
         - \tilde{\phi}_{i_1}^{a}(\mathbf{r})\tilde{\phi}_{i_2}^{a}(\mathbf{r})\bigr] \\
  &\qquad \times u_{\sigma}(\mathbf{R}^{a} + \mathbf{r})\,\dd\mathbf{r} \\
  &\approx \sum_{\nu} w_{a\nu}
     \bigl[\phi_{i_1}^{a}(\mathbf{r}_{a\nu})\phi_{i_2}^{a}(\mathbf{r}_{a\nu}) \\
  &\qquad\quad - \tilde{\phi}_{i_1}^{a}(\mathbf{r}_{a\nu})\tilde{\phi}_{i_2}^{a}(\mathbf{r}_{a\nu})\bigr]
     (\mathcal{I}_a u_{\sigma})(\mathbf{R}^{a} + \mathbf{r}_{a\nu}),
\end{aligned}
  \label{eq:Ma_def}
\end{equation}
where $\{\mathbf{r}_{a\nu}, w_{a\nu}\}$ are the radial--angular quadrature
points and weights inside $\Omega_a$~\cite{Blochl1994,Mortensen2005,Press2007},
and $\mathcal{I}_a$ is a linear interpolation operator that evaluates the
fine-grid field $u_{\sigma}$ at the off-grid points
$\mathbf{R}^a + \mathbf{r}_{a\nu}$. For a spatially constant potential
$u_{\sigma}(\mathbf{r}) = c_0$, Eq.~\eqref{eq:Ma_def} satisfies the PAW overlap
identity $(\mathcal{M}_a u_{\sigma})_{i_1 i_2} = c_0 \Delta O_{i_1 i_2}^a$,
ensuring that a uniform potential shift adds $c_0 \hat{O}$ to
$\hat{H}_{\sigma}[u]$ and leaves the eigenstates unchanged. Analogous to
Eq.~\eqref{eq:paw_density}, the real-space all-electron xc
potential combines the smooth and atom-centered PAW components. As
$u_{\sigma}$ shifts all three xc components of the reference
Hamiltonian $\hat{H}_0$, namely $\tilde{v}_{\xc,\sigma}^{0}$,
$v_{\xc,\sigma}^{a,0}$, and $\tilde{v}_{\xc,\sigma}^{a,0}$, by the same field,
it cancels in the one-center difference and gives
\begin{equation}
\begin{aligned}
  &v_{\xc,\sigma}^{\mathrm{AE}}(\mathbf{r})
  = \tilde{v}_{\xc,\sigma}^{0}(\mathbf{r}) + u_{\sigma}(\mathbf{r}) \\
  &\quad + \sum_{a} \bigl[
      v_{\xc,\sigma}^{a,0}(\mathbf{r} - \mathbf{R}^{a})
    - \tilde{v}_{\xc,\sigma}^{a,0}(\mathbf{r} - \mathbf{R}^{a})
    \bigr],
\end{aligned}
  \label{eq:vxc_ae_rec}
\end{equation}
where $v_{\xc,\sigma}^{a,0} - \tilde{v}_{\xc,\sigma}^{a,0}$ is localized
inside $\Omega_a$ and restores the deep atomic core--valence structure without
introducing component-matching mismatch across the sphere boundaries.

An important numerical consideration is the choice of interpolation operator
$\mathcal{I}_a$. Piecewise cubic Lagrange interpolation~\cite{Press2007} is
only $C^0$-continuous and has discontinuous first derivatives across
fine-grid planes. We instead employ cardinal cubic B-spline
interpolation~\cite{Unser1993a,Unser1999}, which provides $C^2$-continuous
off-grid interpolation with an exact discrete adjoint and factorizes as
\begin{equation}
  \mathcal{I}_a = \mathcal{B}_a \mathcal{P}^{-1},
  \label{eq:bspline_factor}
\end{equation}
where $\mathcal{B}_a$ evaluates the local tensor-product cubic B-spline
expansion supported on the $4^3$ neighboring grid points around each
quadrature point, and $\mathcal{P}$ is the symmetric prefilter diagonalized by
the discrete Fourier transform with eigenvalues~\cite{Unser1993a}
\begin{equation}
  \Lambda(k_1, k_2, k_3)
  = \prod_{\alpha=1}^{3}
    \frac{2 + \cos(2\pi k_\alpha / N_\alpha)}{3}.
  \label{eq:bspline_spec}
\end{equation}
Since $\mathcal{P}$ is real, symmetric, and positive definite,
$\mathcal{P}^{-1}$ is applied to machine precision via a fast Fourier transform
(FFT) pair~\cite{Press2007}, giving the exact discrete adjoint
\begin{equation}
  \mathcal{I}_a^\top = \mathcal{P}^{-1} \mathcal{B}_a^\top.
  \label{eq:bspline_adjoint}
\end{equation}
Accordingly, $\mathcal{M}_a$ admits an exact discrete transpose
$\mathcal{M}_a^\top$ mapping atomic density matrices onto the fine grid.
Defining the fine-grid conjugate valence density
\begin{equation}
\begin{aligned}
  \bar{n}_{\sigma}(\mathbf{r}_m)
  &= (\mathcal{R}^\top \tilde{n}_{v,\sigma})(\mathbf{r}_m) \\
  &\quad + \frac{1}{\Delta V} \sum_{a} (\mathcal{M}_a^\top D_{\sigma}^{a})(\mathbf{r}_m)
\end{aligned}
  \label{eq:rho_conj}
\end{equation}
satisfies the discrete duality identity
\begin{equation}
\begin{aligned}
  &\sum_{\sigma} \Bigl[
    \left\langle \mathcal{R} u_{\sigma},
    \tilde{n}_{v,\sigma} \right\rangle_{c} \\
  &\qquad + \sum_{a} \sum_{i_1 i_2} (\mathcal{M}_a u_{\sigma})_{i_1 i_2}
      D_{\sigma i_1 i_2}^{a}
  \Bigr] \\
  &\quad = \Delta V \sum_{\sigma,m} u_{\sigma}(\mathbf{r}_m)\,
    \bar{n}_{\sigma}(\mathbf{r}_m)
\end{aligned}
  \label{eq:exact_duality}
\end{equation}
to machine precision, where $\langle \cdot, \cdot \rangle_c$ denotes the
discrete spatial inner product on the coarse grid.

Two properties follow from Eqs.~\eqref{eq:paw_ham}--\eqref{eq:exact_duality}.
First, because both $\mathcal{R}u_{\sigma}$ and $\mathcal{M}_a u_{\sigma}$
derive from the same field $u_{\sigma}$, the smooth and one-center potential
corrections are consistent by construction. Second, whenever the target and
reference functionals differ inside $\Omega_a$, the difference between their
one-center potentials is absorbed into $u_{\sigma}$ so that
$D_{\sigma}^{a,\tgt}$ and $\tilde{n}_{v,\sigma}^{\tgt}$ are matched
simultaneously.

The formulation is not restricted to PAW target densities: given an external
all-electron density from quantum Monte Carlo or localized-basis calculations
together with a converged PAW reference Hamiltonian $\hat{H}_0$, the target
valence density can be projected onto the same dual representation via
$\mathcal{I}_a^\top$, as detailed in Section~\ref{sec:s_ext} of the Supporting
Information.

\subsection{Wu--Yang Functional and Variational Kinetic Energy}
\label{sec:wy}

In Lieb's Legendre--Fenchel formulation of DFT~\cite{Lieb1983}, the
noninteracting kinetic energy functional $T_s[n]$
is defined as the supremum over local potentials $v$ of the concave functional
$E_s[v] - \int v(\mathbf{r}) n(\mathbf{r})\,\dd\mathbf{r}$; Wu and
Yang~\cite{Wu2003} turned this variational principle into an optimization
algorithm for KS inversion. In our PAW representation, maximizing the Wu--Yang
functional $W[u]$ with respect to $u = \{u_{\sigma}\}$ is equivalent to
minimizing the convex objective
\begin{equation}
\begin{aligned}
  \mathcal{J}[u] &= -W[u] \\
  &= -E_s[u]
  + \Delta V \sum_{\sigma,m} u_{\sigma}(\mathbf{r}_m)\,
    \bar{n}_{\sigma}^{\tgt}(\mathbf{r}_m),
\end{aligned}
  \label{eq:wy_obj}
\end{equation}
where $E_s[u] = \sum_{\sigma\mathbf{k}n} w_{\mathbf{k}}
f_{\sigma\mathbf{k}n} \varepsilon_{\sigma\mathbf{k}n}[u]$ is the sum of
occupied eigenvalues of $\hat{H}_{\sigma}[u]$, and $\bar{n}_{\sigma}^{\tgt}$
is the target conjugate valence density from Eq.~\eqref{eq:rho_conj}. Since
the trial eigenstates $\{\tilde{\psi}_{\sigma\mathbf{k}n}[u]\}$ minimize
$E_s[u]$ for a fixed $u$, applying the Hellmann--Feynman theorem together with
the duality identity [Eq.~\eqref{eq:exact_duality}] gives the analytic
gradient
\begin{equation}
\begin{aligned}
  g_{\sigma}(\mathbf{r}_m)
  &\equiv \frac{\partial \mathcal{J}}{\partial u_{\sigma}(\mathbf{r}_m)} \\
  &= -\Delta V \bigl[
      \bar{n}_{\sigma}[u](\mathbf{r}_m)
    - \bar{n}_{\sigma}^{\tgt}(\mathbf{r}_m)
    \bigr].
\end{aligned}
  \label{eq:wy_grad}
\end{equation}
Evaluating $g_{\sigma}$ therefore requires only the occupied orbitals of
$\hat{H}_{\sigma}[u]$ at each iteration, avoiding linear-response equations.

Accurate evaluation of the noninteracting kinetic energy $T_s[n^{\tgt}]$
corresponding to a given density without knowing the orbitals \latin{a priori}
is an essential procedure in density functional embedding schemes.
Nevertheless, computing this kinetic energy directly from the inverted orbitals
can introduce significant errors. From
the occupied trial orbitals, the direct PAW orbital kinetic energy is
\begin{equation}
\begin{aligned}
  &T_s^{\orb}[u]
  = \sum_{\sigma\mathbf{k}n} w_{\mathbf{k}} f_{\sigma\mathbf{k}n}
    \bigl\langle \tilde{\psi}_{\sigma\mathbf{k}n} \bigl|
    -\tfrac{1}{2}\nabla^2 \bigr| \tilde{\psi}_{\sigma\mathbf{k}n} \bigr\rangle \\
  &\quad + \sum_{a} \Bigl(
      \sum_{\sigma} \sum_{i_1 i_2} K_{i_1 i_2}^a D_{\sigma i_1 i_2}^{a} + K_c^a
    \Bigr),
\end{aligned}
  \label{eq:ts_direct}
\end{equation}
where $K_{i_1 i_2}^a = \langle \phi_{i_1}^a | -\frac{1}{2}\nabla^2 |
\phi_{i_2}^a \rangle - \langle \tilde{\phi}_{i_1}^a | -\frac{1}{2}\nabla^2 |
\tilde{\phi}_{i_2}^a \rangle$ is the one-center kinetic-energy matrix and
$K_c^a$ is the frozen-core kinetic energy of atom $a$. Although
$T_s^{\orb}[u]$ equals $T_s[n^{\tgt}]$ at exact convergence, $\delta n = n[u]
- n^{\tgt} = 0$, any residual density error introduces a first-order error
$\mathcal{O}(\|\delta n\|)$ into $T_s^{\orb}[u]$. A variationally stationary
estimator follows from Lieb's functional $E_s[v] - \int v(\mathbf{r})
n^{\tgt}(\mathbf{r})\,\dd\mathbf{r}$. Expressing $E_s[u]$ as the sum of the
valence kinetic energy and the trial potential energy, and subtracting the
corresponding potential energy of the target density, yields the variational
kinetic-energy estimator
\begin{equation}
\begin{aligned}
  T_s^{\lieb}[u]
  &= T_s^{\orb}[u]
  + \sum_{\sigma} \left\langle \tilde{v}_{\sigma},\,
      \tilde{n}_{v,\sigma} - \tilde{n}_{v,\sigma}^{\tgt}
    \right\rangle_{c} \\
  &\quad + \sum_{\sigma,a} \sum_{i_1 i_2}
    \bigl(\Delta H_{\sigma i_1 i_2}^a - K_{i_1 i_2}^a\bigr) \\
  &\qquad\quad \times \bigl(D_{\sigma i_1 i_2}^{a} - D_{\sigma i_1 i_2}^{a,\tgt}\bigr).
\end{aligned}
  \label{eq:ts_lieb}
\end{equation}
Because $T_s^{\lieb}[u]$ differs from the concave Wu--Yang functional
$W[u] = -\mathcal{J}[u]$ only by a $u$-independent constant, it provides a
rigorous variational lower bound to $T_s^{\ks}[n^{\tgt}]$ that is stationary at
the optimal potential $u^\star$ and approaches the exact value quadratically
from below, $T_s^{\lieb}[u] = T_s^{\ks}[n^{\tgt}] -
\mathcal{O}(\|\delta n\|^2)$~\cite{Lieb1983,Wu2003}. Consequently,
$T_s^{\lieb}[u]$ can be used directly as a high-accuracy estimator of the
noninteracting kinetic energy for an arbitrary target density, even when the
corresponding orbitals are unknown or small density residuals remain. Moreover,
by the Levy\nobreakdash--Lieb constrained-search definition~\cite{Levy1979,Lieb1983},
$T_s^{\ks}[n^{\tgt}]$ is the minimum noninteracting kinetic energy among all
single-determinant states reproducing $n^{\tgt}$, so any gKS ground state
yielding $n^{\tgt}$ satisfies
\begin{equation}
  \Delta T_s \equiv T_s^{\gks}[n^{\tgt}] - T_s^{\ks}[n^{\tgt}] \ge 0,
  \label{eq:lieb_bound}
\end{equation}
with equality whenever the target functional uses a local KS potential. Thus,
$\Delta T_s$ both quantifies the kinetic-energy excess introduced by
nonmultiplicative gKS operators at fixed density and serves as a variational
consistency check on the PAW inversion; for metals treated with Fermi--Dirac
smearing at electronic temperature $T_{\mathrm{e}}$, Mermin's
finite-temperature variational principle~\cite{Mermin1965} generalizes this
bound to the noninteracting free energy $A_s = T_s - T_{\mathrm{e}} S$
(see Section~\ref{sec:s_mermin} of the Supporting Information).

\subsection{High-Wavevector Regularization}

Minimizing the unregularized objective $\mathcal{J}[u]$ directly on a fine
real-space grid with the limited-memory
Broyden--Fletcher--Goldfarb--Shanno (L-BFGS-B) algorithm~\cite{Byrd1995} can
amplify high-wavevector potential oscillations,
particularly inside the PAW augmentation spheres where the finite partial-wave
basis leaves short-wavelength grid modes weakly constrained by the density. To
suppress these high-$|\mathbf{G}|$ oscillations without distorting the
interstitial potential, we augment the Wu--Yang objective with a Sobolev
regularization term~\cite{HeatonBurgess2007},
$\mathcal{J}_{\lambda}[u] = \mathcal{J}[u] + E_{\lambda}[u]$, where
\begin{equation}
\begin{aligned}
  E_{\lambda}[u]
  &= \frac{\lambda_1}{2} \sum_{\sigma} \int_{\Omega}
      \bigl|\nabla u_{\sigma}(\mathbf{r})\bigr|^2\,\dd\mathbf{r} \\
  &\quad + \frac{\lambda_2}{2} \sum_{\sigma} \int_{\Omega}
      w(\mathbf{r})\,\bigl|\nabla^2 u_{\sigma}(\mathbf{r})\bigr|^2\,\dd\mathbf{r}.
\end{aligned}
  \label{eq:reg_energy}
\end{equation}
In reciprocal space, the global $H^1$ gradient term ($\lambda_1$) and the
sphere-localized $H^2$ biharmonic term ($\lambda_2$) scale as $|\mathbf{G}|^2$
and $|\mathbf{G}|^4$, respectively, thereby selectively damping high-wavevector
components while exerting minimal influence on low- and intermediate-$|\mathbf{G}|$
valence variations. The biharmonic term is confined inside each augmentation
sphere by a $C^1$-continuous radial cosine mask
$w(\mathbf{r}) = \sum_a w_a(|\mathbf{r} - \mathbf{R}^a|)$, with
\begin{equation}
  w_a(r) =
  \begin{cases}
    1, & r \le r_{\mathrm{in}}^{a}, \\
    \frac{1}{2}\bigl[1 + \cos(\pi x_a)\bigr],
      & r_{\mathrm{in}}^{a} < r < r_{\mathrm{out}}^{a}, \\
    0, & r \ge r_{\mathrm{out}}^{a},
  \end{cases}
  \label{eq:sph_mask}
\end{equation}
where $x_a = (r - r_{\mathrm{in}}^{a})/(r_{\mathrm{out}}^{a} - r_{\mathrm{in}}^{a})$
and $0 < r_{\mathrm{in}}^{a} < r_{\mathrm{out}}^{a} < r_c^a$. Because
$w(\mathbf{r})$ vanishes identically outside $r_{\mathrm{out}}^{a} < r_c^a$ and
is symmetrized under the crystal point group, the biharmonic contribution acts
exclusively within the augmentation spheres without directly perturbing the
interstitial potential or breaking crystal symmetry. Both terms and their exact
discrete variational gradient
\begin{equation}
\begin{aligned}
  &\frac{\partial E_{\lambda}}{\partial u_{\sigma}(\mathbf{r}_m)} \\
  &\quad = \Delta V \left[
      -\lambda_1 \nabla^2 u_{\sigma}
      + \lambda_2 \nabla^2 \!\left(w \nabla^2 u_{\sigma}\right)
    \right]_{\mathbf{r}_m}
\end{aligned}
  \label{eq:reg_grad}
\end{equation}
are evaluated efficiently on the periodic fine grid via FFTs and added to
Eq.~\eqref{eq:wy_grad} during standard L-BFGS-B optimization.

\section{Computational Details}
\label{sec:comp}

All forward DFT calculations were performed with the plane-wave PAW code
\textsc{gpaw} (version 26.11)~\cite{Enkovaara2010,Mortensen2024}. The
Wu--Yang PAW inversion algorithm of Section~\ref{sec:theory} was implemented
as an extension to \textsc{gpaw} using its plane-wave eigensolver and PAW
operators. For each of the five solids at its experimental lattice constant
(Table~\ref{tbl:params}), PBE, SCAN, and HSE06 target densities were generated
and inverted using identical geometries, plane-wave cutoffs, real-space grids,
Brillouin-zone meshes, and standard \textsc{gpaw} PBE PAW datasets. A PBE
reference Hamiltonian $\hat{H}_0$ was used for SCAN and HSE06 targets, whereas
an LDA reference was used for known-potential PBE tests while retaining the
same PBE PAW datasets to avoid basis mismatch. Inside each augmentation sphere,
$\mathcal{M}_a$ [Eq.~\eqref{eq:Ma_def}] was evaluated on the PAW logarithmic
radial mesh~\cite{Mortensen2005} combined with a $12 \times 24$
Gauss--Legendre ($\theta$) and uniform ($\varphi$) angular
grid~\cite{Press2007}, exact for spherical-harmonic products up to
$2\ell_{\max}$.

\begin{table*}[htbp]
\caption{Crystal Structures and Numerical Parameters for the Five Representative Solids\textsuperscript{\emph{a}}}
\label{tbl:params}
\centering
\scriptsize
\setlength{\tabcolsep}{3.5pt}
\begin{tabular}{@{}lcccccc@{}}
\toprule
Solid & $a$ (\AA) / & PAW valence ($r_c^a$, Bohr) & $E_{\mathrm{cut}}$ (eV) / & $r_c^{\min}/h$ & $\mathbf{k}$-mesh & $k_{\mathrm{B}} T_{\mathrm{e}}$ (eV) / \\
      & $N_{\mathrm{at}}$ & & fine grid & & ($N_{\mathbf{k}}$) & $N_{\mathrm{b}}$ \\
\midrule
Si (diamond)      & 5.431 / 2              & Si: $4e$ (2.00), $N_v=8$              & 800 / $56^3$ & 17.3 & $10^3$ (47) & 0.02 / 12 \\
MgO (rocksalt)    & 4.212 / 2              & Mg: $10e$ (2.06), O: $6e$ (1.30), $N_v=16$ & 1000 / $48^3$ & 12.4 & $10^3$ (47) & 0.05 / 16 \\
Al (fcc)          & 4.050 / 1              & Al: $3e$ (2.05), $N_v=3$              & 800 / $40^3$ & 17.0 & $12^3$ (72) & 0.10 / 8  \\
Ni (fcc, FM)      & 3.524 / 1              & Ni: $16e$ (2.28), $N_v=16$            & 1000 / $40^3$ & 21.7 & $12^3$ (72) & 0.10 / 16 \\
NiO (AFM-II)\textsuperscript{\emph{b}} & 4.170 / 4 & Ni: $16e$ (2.28), O: $6e$ (1.30), $N_v=44$ & 800 / $72^3$ & 14.9 & $8^3$ (65)  & 0.02 / 36 \\
\bottomrule
\end{tabular}

\vspace{2pt}
\raggedright\footnotesize
\textsuperscript{\emph{a}}All calculations use $\Gamma$-centered $\mathbf{k}$-point meshes ($N_{\mathbf{k}}$ irreducible Brillouin-zone $\mathbf{k}$-points), fine-grid spacing $h$, Fermi--Dirac smearing width $k_{\mathrm{B}} T_{\mathrm{e}}$, and $N_{\mathrm{b}}$ bands. Identical grids and meshes are used for PBE, SCAN, and HSE06 target functionals; Si uses an explicit $28^3$ coarse ($56^3$ fine) grid so both atomic sites lie on grid nodes.
\textsuperscript{\emph{b}}Niggli-reduced~\cite{Krivy1976} 4-atom AFM-II rhombohedral cell derived from the cubic lattice constant $a = 4.170\text{ \AA}$, with explicit $36^3$ coarse ($72^3$ fine) FFT grid.
\end{table*}

Target self-consistent-field calculations were converged to
$\le 5 \times 10^{-7}\text{ eV}/e$ in total energy and $\le 10^{-6}\,e/e$ in
density residual, and fixed-potential PAW eigenvalue problems during inversion
were solved by Davidson diagonalization~\cite{Davidson1975} to an eigenstate
residual tolerance of $10^{-10}$. Crystal point-group symmetry was enforced on
$u_{\sigma}$ and $g_{\sigma}$ so that Brillouin-zone sums could be restricted
to the irreducible wedge, and the arbitrary additive constant in $u_{\sigma}$
was fixed by projecting out its spatial mean. Unless stated otherwise, the
Sobolev regularization parameters in
Eqs.~\eqref{eq:reg_energy}--\eqref{eq:reg_grad} were set to
$\lambda_1 = 10^{-6}\text{ Ha}^{-1}\text{Bohr}^{-1}$,
$\lambda_2 = 10^{-8}\text{ Ha}^{-1}\text{Bohr}$,
$r_{\mathrm{in}}^a = 0.60\,r_c^a$, and $r_{\mathrm{out}}^a = 0.95\,r_c^a$.
Inversions ran for up to 200 objective evaluations and terminated earlier upon
L-BFGS-B gradient convergence. Electronic band structures were then evaluated
non-self-consistently from the converged KS potentials along standard
high-symmetry Brillouin-zone paths (see Table~\ref{tbl:s_repro} in the
Supporting Information).

To quantify the all-electron density error on both the smooth grid and the
augmentation spheres, we evaluate the normalized $L^1$ error per valence
electron, $\mathcal{E}_1 = \tilde{\mathcal{E}}_1 + \mathcal{E}_1^{\mathrm{at}}$,
where
\begin{equation}
\begin{aligned}
  \tilde{\mathcal{E}}_1
  &= \frac{1}{N_v} \sum_{\sigma} \int_{\Omega}
     \bigl|\tilde{n}_{\sigma}(\mathbf{r})
         - \tilde{n}_{\sigma}^{\tgt}(\mathbf{r})\bigr|\,\dd\mathbf{r}, \\
  \mathcal{E}_1^{\mathrm{at}}
  &= \frac{1}{N_v} \sum_{\sigma,a} \int_{\Omega_a}
     \bigl|\Delta n_{\sigma}^{a}(\mathbf{r})
         - \Delta n_{\sigma}^{a,\tgt}(\mathbf{r})\bigr|\,\dd\mathbf{r},
\end{aligned}
  \label{eq:e1_def}
\end{equation}
with $\Delta n_{\sigma}^a(\mathbf{r}) = n_{\sigma}^a(\mathbf{r}) -
\tilde{n}_{\sigma}^a(\mathbf{r})$ integrated on the radial--angular quadrature
grid of atom $a$.

\section{Results and Discussion}
\label{sec:results}

\subsection{Convergence and Known-Potential Validation}

Discrete PAW operator consistency and analytic gradients
[Eq.~\eqref{eq:wy_grad}] were first verified against central finite differences
for all five solids (see Table~\ref{tbl:s_fd} in the Supporting Information).

\begin{figure*}[htbp]
  \centering
  \includegraphics[width=\textwidth]{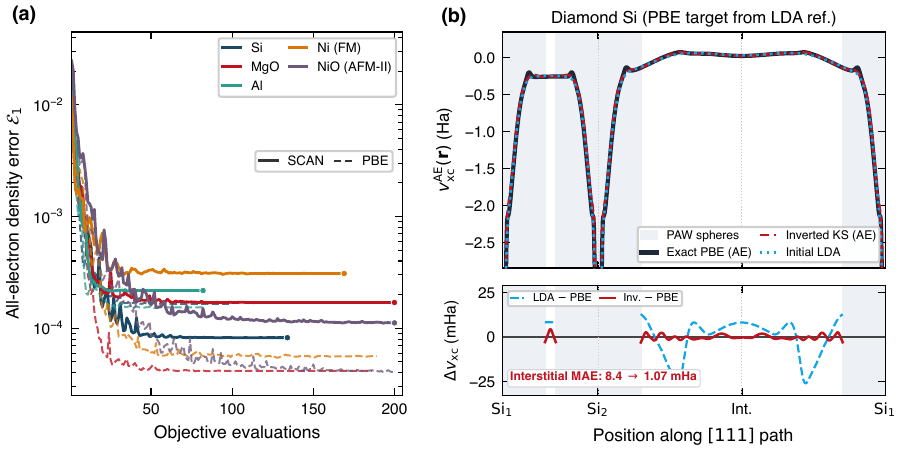}
  \caption{(a) All-electron density error $\mathcal{E}_1$
  versus objective evaluations for all five solids using SCAN targets from a
  PBE reference (solid, markers at termination) and PBE targets from an LDA
  reference (dashed).
  (b) Top: all-electron xc potential
  $v_{\xc}^{\mathrm{AE}}(\mathbf{r})$ (shifted to zero interstitial average)
  along the $[111]$ path of diamond Si for a PBE target inverted from LDA,
  with shaded PAW augmentation spheres. Bottom: pointwise interstitial error $\Delta v_{\xc}(\mathbf{r}) = v_{\xc}(\mathbf{r}) -
  v_{\xc}^{\mathrm{PBE}}(\mathbf{r})$.}
  \label{fig:conv_gt}
\end{figure*}

Figure~\ref{fig:conv_gt}(a) illustrates the inversion convergence across the
five solids. All 15 inversions reach all-electron density errors of
$\mathcal{E}_1 \sim 4 \times 10^{-5}$--$5 \times 10^{-4}$ per valence electron
within 81--200 objective evaluations (81--84 for Al, 98--138 for Si, 175--200
for MgO and FM Ni, and 200 for AFM-II NiO), regardless of whether the target is
PBE, SCAN, or HSE06 (see Table~\ref{tbl:s_e1} in the Supporting Information).
The slightly higher $\mathcal{E}_1$ plateau in FM fcc Ni under SCAN and HSE06
($3$--$5 \times 10^{-4}$) reflects the stationary balance between the density
residual and fixed high-wavevector regularization inside its large augmentation
sphere ($r_c = 2.28\text{ Bohr}$, enclosing steep $3p$ and $3d$ shells);
without regularization, the same FM Ni SCAN inversion reaches
$\mathcal{E}_1 < 10^{-5}$ at the expense of intra-sphere oscillations.

To validate potential recovery against an exact reference, PBE target densities
were inverted from an LDA reference potential. As shown for diamond Si in
Figure~\ref{fig:conv_gt}(b), the reconstructed all-electron potential
$v_{\xc}^{\mathrm{AE}}(\mathbf{r})$ [Eq.~\eqref{eq:vxc_ae_rec}] closely
reproduces exact PBE across both the augmentation spheres and the interstitial
region, reducing the $[111]$-path interstitial mean absolute error (MAE)
relative to exact PBE from $8.4\text{ mHa}$ for the initial LDA reference to
$1.1\text{ mHa}$ after inversion. Across all five solids, the inverted PBE
potentials reproduce exact three-dimensional interstitial potentials within a
few mHa, variational kinetic energies within $\sim 1\text{ meV/atom}$, and KS band
gaps within $\sim 10\text{ meV}$ (see Table~\ref{tbl:s_gt} in the Supporting
Information).

\subsection{Reconstructed All-Electron xc Potentials}

\begin{figure*}[htbp]
  \centering
  \includegraphics[width=\textwidth]{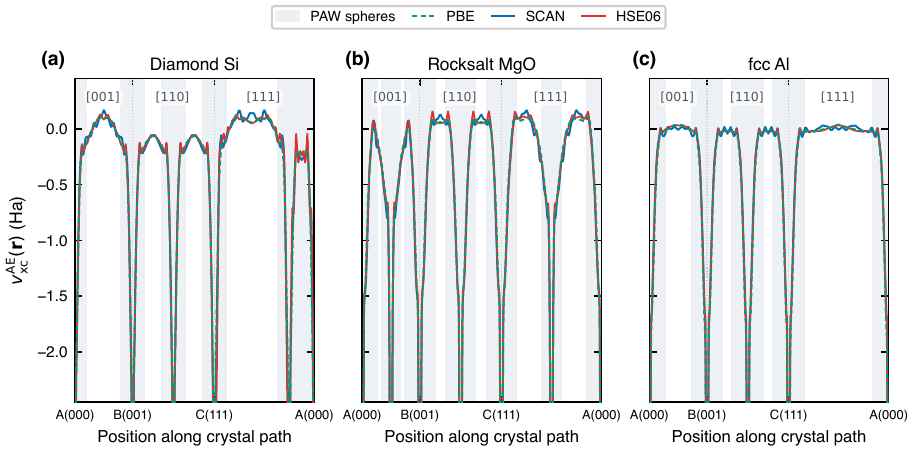}
  \caption{Reconstructed all-electron xc potentials
  $v_{\xc}^{\mathrm{AE}}(\mathbf{r})$ (shifted to zero interstitial average)
  for PBE (dashed green), SCAN (solid blue), and HSE06 (solid red) target
  densities in (a) diamond Si, (b) rocksalt MgO, and (c) fcc Al along the
  closed path $A(0,0,0) \to B(0,0,1) \to C(1,1,1) \to A(0,0,0)$ in the
  conventional cubic cell, traversing the $[001]$, $[110]$, and $[111]$
  crystallographic directions. Shaded bands indicate the PAW augmentation
  spheres.}
  \label{fig:ae_nonmag}
\end{figure*}

\begin{figure*}[htbp]
  \centering
  \includegraphics[width=\textwidth]{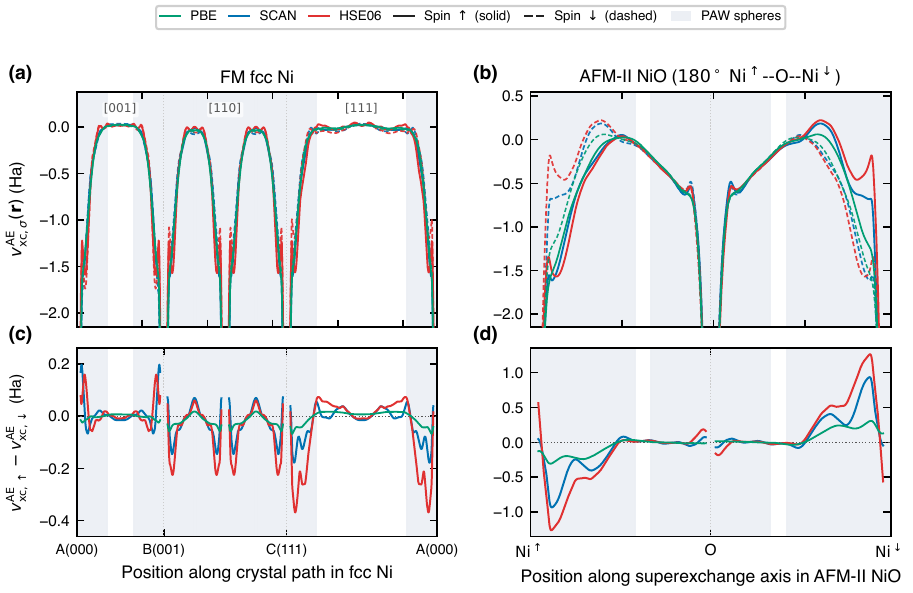}
  \caption{Spin-resolved all-electron xc potentials
  $v_{\xc,\sigma}^{\mathrm{AE}}(\mathbf{r})$ (shifted by the spin-averaged
  interstitial mean; top panels: spin $\uparrow$ solid, spin $\downarrow$
  dashed) and
  spin-potential differences $v_{\xc,\uparrow}^{\mathrm{AE}}(\mathbf{r}) -
  v_{\xc,\downarrow}^{\mathrm{AE}}(\mathbf{r})$ (bottom panels, omitting the
  immediate nuclear core origin) for PBE (green), SCAN (blue), and HSE06
  (red): (a,c) FM fcc Ni along the closed path $A(0,0,0) \to
  B(0,0,1) \to C(1,1,1) \to A(0,0,0)$ in the conventional cubic cell with a
  common Fermi level; (b,d) AFM-II NiO along the $180^\circ$
  $\mathrm{Ni}^\uparrow$--$\mathrm{O}$--$\mathrm{Ni}^\downarrow$ superexchange
  axis. Shaded bands indicate the PAW augmentation spheres.}
  \label{fig:ae_mag}
\end{figure*}

Figures~\ref{fig:ae_nonmag} and~\ref{fig:ae_mag} compare the reconstructed
all-electron xc potentials $v_{\xc,\sigma}^{\mathrm{AE}}(\mathbf{r})$
[Eq.~\eqref{eq:vxc_ae_rec}] from PBE, SCAN, and HSE06 target densities in
all five solids.

For covalent diamond Si [Figure~\ref{fig:ae_nonmag}(a)], all three functionals
produce deep atomic wells, a local minimum at the covalent bond midpoint, and a
broad plateau across the tetrahedral interstitial region along the $[111]$
segment. Under SCAN, weak spatial modulations appear along this $[111]$
interstitial segment, consistent with recent PAW inversion results for SCAN in
Si~\cite{Dabbaghi2026}, while the HSE06 potential remains
nearly featureless in the interstitial region. For rocksalt MgO
[Figure~\ref{fig:ae_nonmag}(b)], the potentials exhibit strong cation--anion
asymmetry, with narrower $\mathrm{Mg}^{2+}$ wells and broader $\mathrm{O}^{2-}$
wells separated by pronounced interstitial maxima; SCAN and HSE06 follow each
other closely through the oxygen valence shell and interstitial region. For fcc
Al [Figure~\ref{fig:ae_nonmag}(c)], nearly free-electron screening yields a flat
interstitial potential for all three functionals, while the atomic regions
exhibit deep core wells with distinct $2p/3s$ shell shoulders.

In FM fcc Ni [Figure~\ref{fig:ae_mag}(a,c)], the interstitial region is nearly
flat and weakly spin-polarized, while the majority-spin potential deepens
selectively inside the Ni $3d$ valence shell. Moving from PBE to SCAN and HSE06
amplifies this spin-potential difference and reveals pronounced crystal-field
anisotropy between the $[110]$ and $[111]$ directions, tracking the increase in
local magnetic moment from $0.65$ (PBE) to $0.93\,\mu_{\mathrm{B}}$ (HSE06).

In AFM-II NiO along the $180^\circ$
$\mathrm{Ni}^\uparrow$--$\mathrm{O}$--$\mathrm{Ni}^\downarrow$ superexchange
axis [Figure~\ref{fig:ae_mag}(b,d)], the local spin potential depends strongly
on the target functional. Moving from PBE to SCAN and HSE06 deepens the
majority-spin $3d$ well while building a repulsive minority-spin barrier inside
the Ni augmentation sphere, increasing the peak amplitude of
$v_{\xc,\uparrow}^{\mathrm{AE}} - v_{\xc,\downarrow}^{\mathrm{AE}}$ fourfold
(from $\pm 0.31\text{ Ha}$ in PBE to $\pm 1.26\text{ Ha}$ in HSE06). For all
three functionals, $v_{\xc,\uparrow}^{\mathrm{AE}} -
v_{\xc,\downarrow}^{\mathrm{AE}}$ is antisymmetric under spin-flip translation,
vanishes at the bridging O nucleus, and changes sign across the bridging O
$2p$ shell between the oppositely polarized $\mathrm{Ni}$ sites.

\subsection{Band-Gap Decomposition and Variational Kinetic Energies}
\label{sec:gaps_ke}

\begin{figure*}[htbp]
  \centering
  \includegraphics[width=\textwidth]{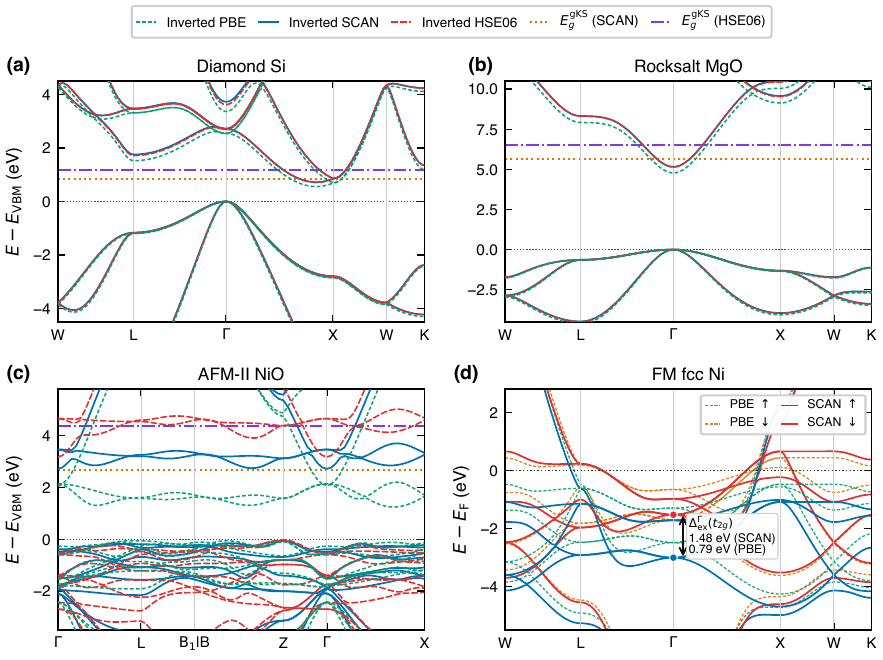}
  \caption{Electronic band structures obtained from the inverted KS potentials
  along high-symmetry Brillouin-zone paths for (a) diamond Si, (b) rocksalt
  MgO, (c) AFM-II NiO, and (d) FM fcc Ni. In panels (a)--(c), energies are
  aligned to the valence-band maximum ($E_{\mathrm{VBM}} = 0$), and the
  horizontal lines indicate the band gaps $E_g^{\gks}$ from the forward SCAN
  and HSE06 calculations, so that their separation from the inverted
  conduction-band minimum illustrates $\Delta_{\xc}$. In panel (d),
  spin-resolved bands from the inverted PBE (dashed) and SCAN (solid)
  potentials obtained with a common Fermi level ($\mu_\uparrow =
  \mu_\downarrow = E_{\mathrm{F}}$) are compared, with the $\Gamma$-point
  $t_{2g}$ exchange splitting annotated.}
  \label{fig:bands}
\end{figure*}

Table~\ref{tbl:gaps} and Figure~\ref{fig:bands} compare the band gaps from the
forward target calculations with the band structures and band gaps obtained
from the inverted KS potentials for the three gapped solids and FM fcc Ni. In
Si and MgO [Figure~\ref{fig:bands}(a,b)], moving from PBE to SCAN widens the
inverted KS band gap by $0.16$ and $0.38\text{ eV}$, respectively, whereas
moving further from SCAN to HSE06 leaves the inverted KS band gaps essentially
unchanged ($< 0.01\text{ eV}$) despite substantial widening of the target gKS
gaps. Almost the entire SCAN-to-HSE06 gap expansion in both solids therefore
enters through the xc derivative discontinuity
$\Delta_{\xc} = E_g^{\gks} - E_g^{\ks}$ introduced by screened Fock exchange,
reaching $0.44\text{ eV}$ in Si and $1.36\text{ eV}$ in MgO, in agreement with
gKS theory and recent periodic inversion
studies~\cite{Perdew2017,Ravindran2025,Dabbaghi2026}.

\begin{table*}[htbp]
\caption{Band Gaps and xc Derivative Discontinuities (in eV) of the Target Functionals and Inverted KS Potentials\textsuperscript{\emph{a}}}
\label{tbl:gaps}
\centering
\footnotesize
\setlength{\tabcolsep}{6pt}
\begin{tabular}{@{}lcccccccc@{}}
\toprule
& \multicolumn{2}{c}{PBE} & \multicolumn{3}{c}{SCAN} & \multicolumn{3}{c}{HSE06} \\
\cmidrule(lr){2-3} \cmidrule(lr){4-6} \cmidrule(lr){7-9}
Solid & Target & KS & Target & KS & $\Delta_{\xc}$ & Target & KS & $\Delta_{\xc}$ \\
      &        & (inverted) & & (inverted) & & & (inverted) & \\
\midrule
Si           & 0.58 & 0.57 & 0.83 & 0.73 & 0.09 & 1.17 & 0.72 & 0.44 \\
MgO          & 4.77 & 4.78 & 5.62 & 5.16 & 0.47 & 6.52 & 5.16 & 1.36 \\
NiO (AFM-II) & 0.96 & 0.97 & 2.66 & 2.54 & 0.12 & 4.37 & 3.18 & 1.18 \\
\bottomrule
\end{tabular}

\vspace{2pt}
\raggedright\footnotesize
\textsuperscript{\emph{a}}For the gKS functionals SCAN and HSE06, $\Delta_{\xc} = E_g^{\gks} - E_g^{\ks}$.
\end{table*}

AFM-II NiO behaves qualitatively differently [Figure~\ref{fig:bands}(c)].
Consistent with enhanced Ni $3d$ localization under SCAN~\cite{Zhang2020}, over
$90\%$ of the PBE-to-SCAN gap expansion ($0.96$ to $2.66\text{ eV}$) is captured
by the inverted spin-dependent KS potential, leaving a modest $\Delta_{\xc}$ of
$0.12\text{ eV}$. Between SCAN and HSE06, the additional gap widening divides
between a $0.64\text{ eV}$ increase in the inverted KS band gap, driven by the
stronger minority-spin $3d$ barrier [Figure~\ref{fig:ae_mag}(b,d)], and a rise
in $\Delta_{\xc}$ from $0.12$ to $1.18\text{ eV}$.

In a spin-polarized metal such as FM fcc Ni [Figure~\ref{fig:bands}(d)], fixing
the spin populations $N_{\uparrow}$ and $N_{\downarrow}$ separately leaves the
relative additive constant between $u_{\uparrow}$ and $u_{\downarrow}$
undetermined, producing an unphysical splitting between the spin-channel Fermi
levels ($\mu_{\uparrow} \neq \mu_{\downarrow}$). Enforcing a common Fermi level
($\mu_{\uparrow} = \mu_{\downarrow} = E_{\mathrm{F}}$) instead couples the spin
populations to this relative shift, so the Wu--Yang optimization fixes it
variationally and reproduces the target magnetic moment automatically
(see Table~\ref{tbl:s_ni_align} in the Supporting Information). Under this
alignment, the $\Gamma$-point $t_{2g}$ exchange splitting of the inverted
spin-resolved bands increases from $0.79\text{ eV}$ (PBE) to $1.48\text{ eV}$
(SCAN), and further to $2.76\text{ eV}$ for HSE06 [not plotted in
Figure~\ref{fig:bands}(d); see Table~\ref{tbl:s_ni_gamma} and
Figure~\ref{fig:s_ni_hse06} in the Supporting Information], where the
minority-spin $e_g$ and $t_{2g}$ levels invert.

\begin{table*}[htbp]
\caption{Noninteracting Kinetic- and Free-Energy Differences (in meV/atom) from SCAN and HSE06 Inversions\textsuperscript{\emph{a}}}
\label{tbl:ke}
\centering
\footnotesize
\setlength{\tabcolsep}{7pt}
\begin{tabular}{@{}lcccccc@{}}
\toprule
& \multicolumn{3}{c}{SCAN} & \multicolumn{3}{c}{HSE06} \\
\cmidrule(lr){2-4} \cmidrule(lr){5-7}
Solid & $|T_s^{\orb} - T_s^{\lieb}|$ & $\Delta T_s$ & $\Delta A_s$ & $|T_s^{\orb} - T_s^{\lieb}|$ & $\Delta T_s$ & $\Delta A_s$ \\
\midrule
Si           & 27.25   & $+5.13$  & ---     &  37.23 & $+5.01$ & ---      \\
MgO          & 26.81   & $+4.90$  & ---     &  76.95 & $+4.87$ & ---      \\
Al           & $<0.01$ & $+4.67$  & $+4.72$ &  22.75 & $-0.29$ & $+1.24$  \\
Ni (FM)      & 51.29   & $+0.55$  & $+2.50$ & 503.20 & $+0.68$ & $+10.91$ \\
NiO (AFM-II) & 21.52   & $+14.63$ & ---     & 138.73 & $+6.96$ & ---      \\
\bottomrule
\end{tabular}

\vspace{2pt}
\raggedright\footnotesize
\textsuperscript{\emph{a}}Difference between the direct orbital kinetic energy $T_s^{\orb}$ [Eq.~\eqref{eq:ts_direct}] and the variational kinetic energy $T_s^{\lieb}$ [Eq.~\eqref{eq:ts_lieb}], along with the gKS--KS kinetic-energy difference $\Delta T_s = T_s^{\gks} - T_s^{\lieb}$ and noninteracting free-energy difference $\Delta A_s = A_s^{\gks} - A_s^{\lieb}$ ($A_s = T_s - T_{\mathrm{e}} S$). Electronic entropy vanishes ($S = 0$) in the three gapped solids, so $\Delta A_s = \Delta T_s$. Kinetic-energy convergence trajectories and complete per-atom values are provided in Figure~\ref{fig:s_ke_conv} and Table~\ref{tbl:s_ke_full} of the Supporting Information.
\end{table*}

Table~\ref{tbl:ke} compares the variational kinetic energy $T_s^{\lieb}$
[Eq.~\eqref{eq:ts_lieb}] against direct orbital evaluation
[Eq.~\eqref{eq:ts_direct}] and summarizes the gKS--KS kinetic- and free-energy
differences for SCAN and HSE06. Because $T_s^{\lieb}$ is stationary to first
order in the density residual, it converges monotonically from below, reaching
$1\text{ meV/atom}$ in $3$--$21$ evaluations and $0.1\text{ meV/atom}$ in
$6$--$52$ evaluations across all 15 inversions. By contrast, direct evaluation
of $T_s^{\orb}$ retains a first-order $\mathcal{O}(\|\delta n\|)$ error,
leaving substantial residual errors (up to $503.20\text{ meV/atom}$ in FM Ni
under HSE06) even after $\mathcal{E}_1$ reaches order $10^{-4}$.

Table~\ref{tbl:ke} also separates the gKS--KS kinetic-energy difference into
gapped and metallic regimes. In all gapped solids, the zero-temperature
Levy--Lieb bound $\Delta T_s > 0$ [Eq.~\eqref{eq:lieb_bound}] holds, with
$\Delta T_s$ consistently larger for SCAN than for HSE06 and peaking in AFM-II
NiO, where $\partial e_{\xc}/\partial \tau$ acts strongly on localized Ni $3d$
shells. In metals treated with Fermi--Dirac smearing at electronic temperature
$T_{\mathrm{e}}$, the variational quantity is the noninteracting free energy
$A_s = T_s - T_{\mathrm{e}} S$, so Mermin's finite-temperature variational
principle~\cite{Mermin1965} requires $\Delta A_s \ge 0$ rather than
$\Delta T_s \ge 0$. Under HSE06, screened Fock exchange widens the occupied
bands and lowers the density of states at $E_{\mathrm{F}}$, reducing the
electronic entropy magnitude relative to the narrower bands of the inverted KS
potential. As a
result, $\Delta T_s$ turns slightly negative at $-0.29\text{ meV/atom}$ in Al,
while including electronic entropy restores $\Delta A_s = +1.24\text{ meV/atom}
> 0$ in Al and raises the free-energy margin in FM Ni from
$\Delta T_s = +0.68$ to $\Delta A_s = +10.91\text{ meV/atom}$.

\subsection{Effect of High-Wavevector Regularization}

\begin{figure*}[htbp]
  \centering
  \includegraphics[width=\textwidth]{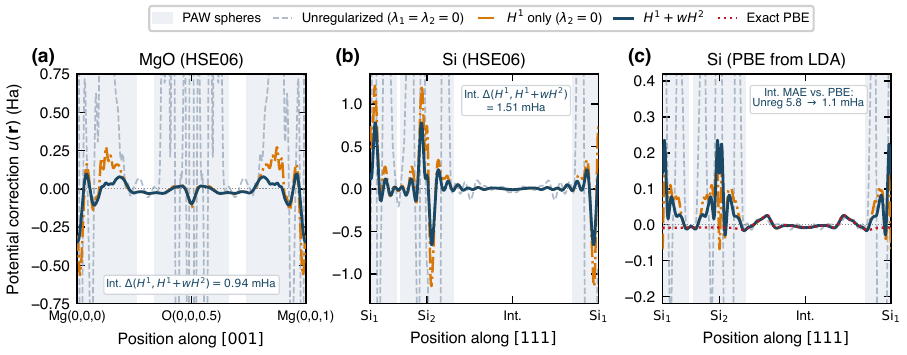}
  \caption{Effect of high-wavevector Sobolev regularization on the potential
  correction $u(\mathbf{r})$ (shifted to zero interstitial average) comparing
  unregularized ($\lambda_1 = \lambda_2 = 0$, dashed gray), global $H^1$
  ($\lambda_1 = 10^{-6}\text{ Ha}^{-1}\text{Bohr}^{-1}$, $\lambda_2 = 0$,
  dash-dotted orange), and sphere-localized $H^1 + w H^2$
  ($\lambda_2 = 10^{-8}\text{ Ha}^{-1}\text{Bohr}$, solid blue) inversions for
  (a) rocksalt MgO (HSE06) along $[001]$, (b) diamond Si (HSE06) along $[111]$,
  and (c) known-potential diamond Si (PBE inverted from LDA) along $[111]$,
  where the dotted red curve shows the exact PBE target difference
  $v_{\xc}^{\mathrm{PBE}} - v_{\xc}^{\mathrm{LDA}}$. Shaded bands mark the
  PAW augmentation spheres.}
  \label{fig:regularization}
\end{figure*}

Obtaining smooth, physically meaningful local potentials across both covalent
and ionic crystals requires controlling weakly constrained high-wavevector
modes inside the PAW augmentation spheres without distorting the interstitial
region. Figure~\ref{fig:regularization} compares unregularized
($\lambda_1 = \lambda_2 = 0$), global $H^1$
($\lambda_1 = 10^{-6}\text{ Ha}^{-1}\text{Bohr}^{-1}$, $\lambda_2 = 0$), and
sphere-localized $H^1 + w H^2$
($\lambda_2 = 10^{-8}\text{ Ha}^{-1}\text{Bohr}$) inversions across three
representative benchmarks: rocksalt MgO (HSE06), diamond Si (HSE06), and
known-potential diamond Si (PBE inverted from LDA). Complete quantitative
metrics for all three cases are tabulated in Table~\ref{tbl:s_reg} of the
Supporting Information.

Across all three systems, unregularized inversion develops large
high-wavevector oscillations inside the augmentation spheres that spill over
into the interstitial region. In rocksalt MgO [Figure~\ref{fig:regularization}(a)]
and diamond Si [Figure~\ref{fig:regularization}(b)] under HSE06, introducing
global $H^1$ regularization suppresses the interstitial noise and reduces the
intra-sphere curvature by roughly an order of magnitude, while leaving residual
oscillations inside the Mg, O, and Si spheres. Adding the sphere-localized
$H^2$ term eliminates these residual intra-sphere oscillations while leaving
physical observables essentially unchanged: relative to $H^1$ regularization
alone, the interstitial potential along the plotted paths shifts by only
$0.94\text{ mHa}$ in MgO and $1.51\text{ mHa}$ in Si, $T_s^{\lieb}$ changes by
less than $1\text{ meV/atom}$, and $E_g^{\ks}$ changes by less than
$0.02\text{ eV}$.

The known-potential Si PBE benchmark [Figure~\ref{fig:regularization}(c)]
confirms that regularization improves rather than degrades quantitative
potential accuracy. Whereas unregularized inversion suffers from pronounced
intra-sphere spikes and an interstitial MAE of $5.8\text{ mHa}$ along $[111]$
relative to exact PBE, combining $H^1$ and sphere-localized $H^2$
regularization reduces the interstitial MAE to $1.1\text{ mHa}$ while
reproducing $T_s^{\mathrm{PBE}}$ to within $0.06\text{ meV/atom}$ and
$E_g^{\mathrm{PBE}}$ to within $0.01\text{ eV}$. Remaining minor variations
near the augmentation-sphere boundaries reflect the finite PAW partial-wave
representation~\cite{Dabbaghi2026}.

\section{Conclusions}
\label{sec:conclusions}

We have developed a variational KS inversion method for periodic solids within
the PAW formalism. By maximizing the Wu--Yang functional around a fixed
reference Hamiltonian and mapping a single fine-grid potential correction onto
the PAW quadrature grids through $C^2$ cubic B-spline interpolation with an
exact discrete adjoint, the formulation maintains consistency between the smooth
and one-center potentials and evaluates exact gradients from occupied orbitals
alone. Combined with high-wavevector Sobolev regularization and standard
L-BFGS-B optimization, the algorithm interfaces directly with unmodified
\textsc{gpaw} and converges reliably within 81--200 objective evaluations
across covalent, ionic, metallic, and multi-atom magnetic crystals.

Benchmark calculations spanning covalent, ionic, metallic, and magnetic solids
across semilocal, meta-GGA, and hybrid target densities demonstrate that this
framework reliably recovers all-electron xc potentials, distinguishes
local-potential band-gap opening from the xc derivative discontinuity in gKS
functionals, and delivers variationally stationary noninteracting kinetic and
free energies free of first-order density-residual errors. For
target densities whose near-nuclear behavior differs sharply from the reference
potential, such as Hartree--Fock or correlated wavefunction densities,
augmenting the grid representation with compact atom-centered radial functions
that preserve exact discrete adjoints offers a natural extension. Overall, the
method provides an efficient foundation for all-electron xc potential analysis
and quantum embedding in solids.

\section*{Data and Software Availability}

The \textsc{gpaw} extension implementing the PAW KS inversion method, together
with the benchmark calculation outputs and plotting scripts required to
reproduce the results and figures in this work, will be provided by the authors
upon reasonable request.

\begin{acknowledgement}
The authors thank Ningyi Lyu for helpful discussions. We thank ByteDance STEM
group for inspiration and encouragement. We are supported by the Science
Challenge Project under Grant No.~TZ02052013, the National Science Foundation
of China under Grants No.~123B2048, 12522410, 12550005, 12234001, 12474215,
62321004, and the National Key Laboratory of Computational Physics under Grant
No.~SYSM-2026-WDZC-04.
\end{acknowledgement}

\begin{suppinfo}
The Supporting Information is appended below and contains:
(Section~\ref{sec:s_math}) projection of external all-electron densities onto
the PAW grid and the finite-temperature Mermin variational formulation;
(Section~\ref{sec:s_verify}) finite-difference gradient verification
(Table~\ref{tbl:s_fd}) and PAW dataset and Brillouin-zone path specifications
(Table~\ref{tbl:s_repro});
(Section~\ref{sec:s_conv}) complete density errors, evaluation counts, and
known-potential PBE validation across all five solids
(Tables~\ref{tbl:s_e1}--\ref{tbl:s_gt});
(Section~\ref{sec:s_ke}) variational versus direct kinetic-energy convergence
trajectories (Figure~\ref{fig:s_ke_conv}) and full kinetic-energy and
electronic-entropy values (Table~\ref{tbl:s_ke_full});
(Section~\ref{sec:s_ni}) Fermi-level alignment analysis
(Table~\ref{tbl:s_ni_align}), $\Gamma$-point $3d$ eigenvalues
(Table~\ref{tbl:s_ni_gamma}), and the inverted HSE06 band structure
(Figure~\ref{fig:s_ni_hse06}) for FM fcc Ni; and
(Section~\ref{sec:s_reg}) regularization comparison and sensitivity analysis
(Table~\ref{tbl:s_reg}).
\end{suppinfo}

\bibliography{references}

\clearpage
\onecolumn

\setcounter{section}{0}
\setcounter{subsection}{0}
\setcounter{equation}{0}
\setcounter{figure}{0}
\setcounter{table}{0}
\renewcommand{\thesection}{S\arabic{section}}
\renewcommand{\thesubsection}{S\arabic{section}.\arabic{subsection}}
\renewcommand{\theequation}{S\arabic{equation}}
\renewcommand{\thefigure}{S\arabic{figure}}
\renewcommand{\thetable}{S\arabic{table}}
\renewcommand{\theHsection}{S\arabic{section}}
\renewcommand{\theHsubsection}{S\arabic{section}.\arabic{subsection}}
\renewcommand{\theHequation}{S\arabic{equation}}
\renewcommand{\theHfigure}{S\arabic{figure}}
\renewcommand{\theHtable}{S\arabic{table}}

\begin{center}
  \rule{\textwidth}{0.8pt}\\[8pt]
  {\large\bfseries Supporting Information for:}\\[4pt]
  {\Large\bfseries Efficient Kohn--Sham Inversion for Solids}\\[6pt]
  {\normalsize Yi Shi, Yi Yang, and Xin-Zheng Li\textsuperscript{*}}\\[6pt]
  \rule{\textwidth}{0.8pt}
\end{center}
\vspace{6pt}

\section{External Densities and Finite-Temperature Formulation}
\label{sec:s_math}

\subsection[Projection of External All-Electron Densities]{Projection of External All-Electron Densities onto the PAW Grid}
\label{sec:s_ext}

In the main text, the target valence density is written in projector
augmented-wave (PAW) form as $\{\tilde{n}_{v,\sigma}^{\tgt}, D_{\sigma}^{a,\tgt}\}$,
which enters the Wu--Yang objective exclusively through the fine-grid conjugate
valence density
\begin{equation}
  \bar{n}_{\sigma}^{\tgt}(\mathbf{r}_m)
  = \bigl(\mathcal{R}^\top \tilde{n}_{v,\sigma}^{\tgt}\bigr)(\mathbf{r}_m)
  + \frac{1}{\Delta V} \sum_{a}
    \bigl(\mathcal{M}_a^\top D_{\sigma}^{a,\tgt}\bigr)(\mathbf{r}_m).
  \label{eq:s_conj_paw}
\end{equation}
When the target density instead originates from an external all-electron
electronic-structure method (such as quantum Monte Carlo or localized-basis
correlated wavefunction calculations) without a native PAW decomposition, only
the real-space all-electron spin density $n_{\sigma}^{\mathrm{AE},\tgt}(\mathbf{r})$
is provided. Because the frozen core densities $n_{c,\sigma}^{a}(r)$ are fixed
by the PAW dataset, the target valence density is
\begin{equation}
  n_{v,\sigma}^{\mathrm{AE},\tgt}(\mathbf{r})
  = n_{\sigma}^{\mathrm{AE},\tgt}(\mathbf{r})
  - \sum_{a} n_{c,\sigma}^{a}\bigl(|\mathbf{r} - \mathbf{R}^{a}|\bigr).
  \label{eq:s_nval_ae}
\end{equation}
To couple this density consistently to the fine-grid potential correction
$u_{\sigma}(\mathbf{r}_m)$ using the same $C^2$ cubic B-spline interpolation
operator $\mathcal{I}_a$ employed in the one-center potential matrix
$\mathcal{M}_a$, we evaluate the linear pairing
$\int_{\Omega} u_{\sigma}(\mathbf{r})\, n_{v,\sigma}^{\mathrm{AE},\tgt}(\mathbf{r})\,\dd\mathbf{r}$
by splitting the unit cell $\Omega$ into the interstitial region
$\Omega_{\mathrm{int}} = \Omega \setminus \bigcup_a \Omega_a$ and the
non-overlapping augmentation spheres $\Omega_a$:
\begin{equation}
\begin{aligned}
  \int_{\Omega} u_{\sigma}(\mathbf{r})\,
    n_{v,\sigma}^{\mathrm{AE},\tgt}(\mathbf{r})\,\dd\mathbf{r}
  &\approx \Delta V \sum_{\mathbf{r}_m \in \Omega_{\mathrm{int}}}
      u_{\sigma}(\mathbf{r}_m)\, n_{v,\sigma}^{\mathrm{AE},\tgt}(\mathbf{r}_m) \\
  &\quad + \sum_{a,\nu} w_{a\nu}\,
      (\mathcal{I}_a u_{\sigma})(\mathbf{R}^a + \mathbf{r}_{a\nu})\,
      n_{v,\sigma}^{\mathrm{AE},\tgt}(\mathbf{R}^a + \mathbf{r}_{a\nu}).
\end{aligned}
  \label{eq:s_ext_pair}
\end{equation}
Applying the exact discrete transpose $\mathcal{I}_a^\top$ yields an
equivalent fine-grid conjugate target density
\begin{equation}
  \bar{n}_{\sigma}^{\mathrm{ext}}(\mathbf{r}_m)
  = \chi_{\mathrm{int}}(\mathbf{r}_m)\,
    n_{v,\sigma}^{\mathrm{AE},\tgt}(\mathbf{r}_m)
  + \frac{1}{\Delta V} \sum_{a}
    \Bigl[\mathcal{I}_a^\top \bigl(w_a \odot
      n_{v,\sigma}^{\mathrm{AE},\tgt}\bigr)\Bigr](\mathbf{r}_m),
  \label{eq:s_conj_ext}
\end{equation}
where $\chi_{\mathrm{int}}$ is the indicator function of $\Omega_{\mathrm{int}}$
and $(w_a \odot n_{v,\sigma}^{\mathrm{AE},\tgt})_\nu = w_{a\nu}
n_{v,\sigma}^{\mathrm{AE},\tgt}(\mathbf{R}^a + \mathbf{r}_{a\nu})$ is evaluated
on the radial--angular quadrature mesh of atom $a$. Replacing
$\bar{n}_{\sigma}^{\tgt}$ by $\bar{n}_{\sigma}^{\mathrm{ext}}$ in the Wu--Yang
objective and gradient requires no modification to the PAW Hamiltonian,
eigensolver, or optimization loop, while a converged self-consistent PAW LDA or
PBE Hamiltonian for the same crystal serves as the fixed reference $\hat{H}_0$.

\subsection{Finite-Temperature Formulation via Mermin's Variational Principle}
\label{sec:s_mermin}

For metallic systems treated with Fermi--Dirac smearing at finite electronic
temperature $T_{\mathrm{e}}$, the occupations
$f_{\sigma\mathbf{k}n} = \bigl[1 + \exp\bigl((\varepsilon_{\sigma\mathbf{k}n} -
\mu)/(k_{\mathrm{B}} T_{\mathrm{e}})\bigr)\bigr]^{-1}$ minimize the
noninteracting Helmholtz free energy
\begin{equation}
  F_s[u]
  = \sum_{\sigma\mathbf{k}n} w_{\mathbf{k}} f_{\sigma\mathbf{k}n}
      \varepsilon_{\sigma\mathbf{k}n}[u]
  - T_{\mathrm{e}} S[u],
  \label{eq:s_omega}
\end{equation}
subject to $\sum_{\sigma\mathbf{k}n} w_{\mathbf{k}} f_{\sigma\mathbf{k}n} = N_v$,
where the electronic entropy is
\begin{equation}
  S[u]
  = -k_{\mathrm{B}} \sum_{\sigma\mathbf{k}n} w_{\mathbf{k}}
    \Bigl[
      f_{\sigma\mathbf{k}n} \ln f_{\sigma\mathbf{k}n}
      + (1 - f_{\sigma\mathbf{k}n}) \ln(1 - f_{\sigma\mathbf{k}n})
    \Bigr].
  \label{eq:s_entropy}
\end{equation}
Replacing $E_s[u]$ by $F_s[u]$ in the Wu--Yang objective gives
\begin{equation}
  \mathcal{J}_{T_{\mathrm{e}}}[u]
  = -F_s[u]
  + \Delta V \sum_{\sigma,m} u_{\sigma}(\mathbf{r}_m)\,
    \bar{n}_{\sigma}^{\tgt}(\mathbf{r}_m).
  \label{eq:s_wy_mermin}
\end{equation}
Because $\partial F_s / \partial f_{\sigma\mathbf{k}n} = w_{\mathbf{k}}
\mu$ at Fermi--Dirac equilibrium and the total electron number is conserved
($\sum_{\sigma\mathbf{k}n} w_{\mathbf{k}} \partial f_{\sigma\mathbf{k}n} /
\partial u_{\sigma}(\mathbf{r}_m) = 0$), all occupation-response derivatives
cancel identically in the gradient:
\begin{equation}
  \frac{\partial \mathcal{J}_{T_{\mathrm{e}}}}{\partial u_{\sigma}(\mathbf{r}_m)}
  = -\Delta V \bigl[
      \bar{n}_{\sigma}[u](\mathbf{r}_m)
    - \bar{n}_{\sigma}^{\tgt}(\mathbf{r}_m)
    \bigr].
  \label{eq:s_grad_mermin}
\end{equation}
Likewise, adding the corresponding finite-temperature entropy term to the
variational kinetic-energy estimator $T_s^{\lieb}[u]$ yields the variational
noninteracting free energy
\begin{equation}
  A_s^{\lieb}[u]
  = T_s^{\lieb}[u] - T_{\mathrm{e}} S[u]
  \le A_s^{\ks}[n^{\tgt}]
  \le A_s^{\gks}[n^{\tgt}],
  \label{eq:s_as_bound}
\end{equation}
which satisfies Mermin's finite-temperature variational principle
$\Delta A_s \equiv A_s^{\gks}[n^{\tgt}] - A_s^{\lieb}[u] \ge 0$ for any local
trial potential $u$ (including regularized solutions, because $E_{\lambda}[u]$
is excluded from $A_s^{\lieb}[u]$).

\FloatBarrier
\section{Gradient Verification, PAW Datasets, and Brillouin-Zone Paths}
\label{sec:s_verify}

Table~\ref{tbl:s_fd} verifies the analytic directional derivative of the
unregularized Wu--Yang PAW objective against central finite differences
($\varepsilon = 10^{-4}\text{ Ha}$) along random symmetry-respecting
perturbations for all five solids. Relative errors lie between $2.36 \times
10^{-8}$ and $1.25 \times 10^{-4}$, governed solely by finite-difference
truncation and inner eigensolver tolerances; the FFT Sobolev regularization
gradient is exact to machine precision ($< 10^{-14}$). Table~\ref{tbl:s_repro}
lists the PAW datasets and high-symmetry Brillouin-zone paths used for the band
structures in Figure~\ref{fig:bands} of the main text and
Figure~\ref{fig:s_ni_hse06} below.

\begin{table}[htbp]
\caption{Verification of Analytic Wu--Yang PAW Directional Derivatives against Central Finite Differences ($\varepsilon = 10^{-4}\text{ Ha}$)}
\label{tbl:s_fd}
\centering
\footnotesize
\setlength{\tabcolsep}{4.5pt}
\begin{tabular}{@{}llcccc@{}}
\toprule
Solid & Target / Ref. & Analytic (Ha) & Finite diff. (Ha) & Abs. error (Ha) & Rel. error \\
\midrule
Si           & PBE / LDA  & $-2.573539 \times 10^{-4}$ & $-2.573730 \times 10^{-4}$ & $1.91 \times 10^{-8}$  & $7.42 \times 10^{-5}$ \\
Si           & SCAN / PBE & $-3.084429 \times 10^{-4}$ & $-3.084449 \times 10^{-4}$ & $1.99 \times 10^{-9}$  & $6.44 \times 10^{-6}$ \\
MgO          & PBE / LDA  & $-2.104524 \times 10^{-4}$ & $-2.104524 \times 10^{-4}$ & $7.86 \times 10^{-12}$ & $3.73 \times 10^{-8}$ \\
MgO          & SCAN / PBE & $-1.595171 \times 10^{-4}$ & $-1.595171 \times 10^{-4}$ & $3.77 \times 10^{-12}$ & $2.36 \times 10^{-8}$ \\
Al           & PBE / LDA  & $-1.857166 \times 10^{-4}$ & $-1.857182 \times 10^{-4}$ & $1.59 \times 10^{-9}$  & $8.56 \times 10^{-6}$ \\
Al           & SCAN / PBE & $-1.303829 \times 10^{-4}$ & $-1.303839 \times 10^{-4}$ & $1.01 \times 10^{-9}$  & $7.76 \times 10^{-6}$ \\
Ni (FM)      & PBE / LDA  & $-7.457094 \times 10^{-4}$ & $-7.458024 \times 10^{-4}$ & $9.30 \times 10^{-8}$  & $1.25 \times 10^{-4}$ \\
Ni (FM)      & SCAN / PBE & $-1.163542 \times 10^{-3}$ & $-1.163556 \times 10^{-3}$ & $1.45 \times 10^{-8}$  & $1.25 \times 10^{-5}$ \\
NiO (AFM-II) & PBE / LDA  & $-8.654223 \times 10^{-5}$ & $-8.654261 \times 10^{-5}$ & $3.87 \times 10^{-10}$ & $4.47 \times 10^{-6}$ \\
NiO (AFM-II) & SCAN / PBE & $+3.705088 \times 10^{-4}$ & $+3.705086 \times 10^{-4}$ & $1.78 \times 10^{-10}$ & $4.80 \times 10^{-7}$ \\
\bottomrule
\end{tabular}
\end{table}

\begin{table}[htbp]
\caption{GPAW PBE PAW Datasets and High-Symmetry Brillouin-Zone Paths Used for Band-Structure Calculations\textsuperscript{\emph{a}}}
\label{tbl:s_repro}
\centering
\scriptsize
\setlength{\tabcolsep}{5pt}
\begin{tabular}{@{}lll@{}}
\toprule
Solid & PAW dataset(s) (valence states) & Band path (fractional reciprocal coordinates) \\
\midrule
Si, MgO, Ni (fcc) & \texttt{Si} ($3s^2 3p^2$), \texttt{Mg} ($2s^2 2p^6 3s^2$), &
  $W(\tfrac{1}{2},\tfrac{1}{4},\tfrac{3}{4}) \to L(\tfrac{1}{2},\tfrac{1}{2},\tfrac{1}{2}) \to \Gamma(0,0,0) \to X(\tfrac{1}{2},0,\tfrac{1}{2})$ \\
 & \texttt{O} ($2s^2 2p^4$), \texttt{Ni} ($3p^6 3d^8 4s^2$) &
  $\to W(\tfrac{1}{2},\tfrac{1}{4},\tfrac{3}{4}) \to K(\tfrac{3}{8},\tfrac{3}{8},\tfrac{3}{4})$ \\
Al (fcc) & \texttt{Al} ($3s^2 3p^1$) & (Uniform $12^3$ $\Gamma$-centered mesh; bands not plotted) \\
NiO (AFM-II) & \texttt{Ni} ($3p^6 3d^8 4s^2$), \texttt{O} ($2s^2 2p^4$) &
  $\Gamma(0,0,0) \to L(0,-\tfrac{1}{2},0) \to B_1(\tfrac{3}{8},-\tfrac{5}{16},\tfrac{3}{16}) \mid B(\tfrac{5}{16},-\tfrac{5}{16},\tfrac{1}{2})$ \\
 & & $\to Z(0,0,\tfrac{1}{2}) \to \Gamma(0,0,0) \to X(\tfrac{11}{32},-\tfrac{11}{32},0)$ \\
\bottomrule
\end{tabular}

\vspace{2pt}
\raggedright\footnotesize
\textsuperscript{\emph{a}}All calculations use standard \textsc{gpaw} (version 26.11) PBE PAW datasets (\texttt{default} setup). The AFM-II NiO path follows the standard ASE Brillouin-zone convention for the Niggli-reduced 4-atom rhombohedral cell up to the $X$ point plotted in Figure~\ref{fig:bands}(c).
\end{table}

\FloatBarrier
\section{Convergence Metrics and Known-Potential Validation}
\label{sec:s_conv}

Table~\ref{tbl:s_e1} reports the smooth ($\tilde{\mathcal{E}}_1$), one-center
($\mathcal{E}_1^{\mathrm{at}}$), and total ($\mathcal{E}_1$) all-electron
density errors, evaluation counts, and termination conditions for all 15
benchmark inversions. Table~\ref{tbl:s_gt} summarizes the
known-potential PBE validation across all five solids when inverted from an LDA
reference potential.

\begin{table}[htbp]
\caption{Complete All-Electron Density Errors ($\times 10^{-5}$ per Valence Electron), Evaluation Counts, and Termination Conditions for All 15 Benchmark Inversions\textsuperscript{\emph{a}}}
\label{tbl:s_e1}
\centering
\footnotesize
\setlength{\tabcolsep}{6.5pt}
\begin{tabular}{@{}llccccc@{}}
\toprule
Solid & Target / Ref. & $\tilde{\mathcal{E}}_1$ & $\mathcal{E}_1^{\mathrm{at}}$ & $\mathcal{E}_1$ & Evals & Stop \\
\midrule
Si           & PBE / LDA  &  8.39 &  8.12 & 16.51 &  98 & \texttt{gtol}      \\
Si           & SCAN / PBE &  5.35 &  2.90 &  8.25 & 134 & \texttt{gtol}      \\
Si           & HSE06 / PBE& 13.66 & 12.64 & 26.30 & 138 & \texttt{gtol}      \\
MgO          & PBE / LDA  &  2.13 &  2.02 &  4.15 & 186 & \texttt{gtol}      \\
MgO          & SCAN / PBE &  9.10 &  7.92 & 17.01 & 200 & \texttt{max\_eval} \\
MgO          & HSE06 / PBE& 10.94 & 10.75 & 21.69 & 181 & \texttt{gtol}      \\
Al           & PBE / LDA  &  7.87 &  7.53 & 15.40 &  82 & \texttt{gtol}      \\
Al           & SCAN / PBE & 11.70 & 10.07 & 21.78 &  84 & \texttt{gtol}      \\
Al           & HSE06 / PBE& 12.07 & 11.60 & 23.68 &  81 & \texttt{gtol}      \\
Ni (FM)      & PBE / LDA  &  2.87 &  2.73 &  5.60 & 195 & \texttt{gtol}      \\
Ni (FM)      & SCAN / PBE & 15.50 & 15.44 & 30.93 & 175 & \texttt{gtol}      \\
Ni (FM)      & HSE06 / PBE& 26.30 & 26.43 & 52.72 & 200 & \texttt{max\_eval} \\
NiO (AFM-II) & PBE / LDA  &  2.20 &  1.93 &  4.13 & 200 & \texttt{max\_eval} \\
NiO (AFM-II) & SCAN / PBE &  6.07 &  5.11 & 11.18 & 200 & \texttt{max\_eval} \\
NiO (AFM-II) & HSE06 / PBE&  9.83 &  9.82 & 19.65 & 200 & \texttt{max\_eval} \\
\bottomrule
\end{tabular}

\vspace{2pt}
\raggedright\footnotesize
\textsuperscript{\emph{a}}All runs use standard L-BFGS-B optimization with Sobolev regularization ($\lambda_1 = 10^{-6}\text{ Ha}^{-1}\text{Bohr}^{-1}$, $\lambda_2 = 10^{-8}\text{ Ha}^{-1}\text{Bohr}$). FM Ni entries correspond to common-Fermi-level ($\mu_\uparrow = \mu_\downarrow$) inversions. \texttt{gtol} indicates L-BFGS-B gradient convergence; \texttt{max\_eval} indicates the 200-evaluation budget.
\end{table}

\begin{table}[htbp]
\caption{Known-Potential PBE Validation (Inverted from an LDA Reference Potential) across All Five Solids\textsuperscript{\emph{a}}}
\label{tbl:s_gt}
\centering
\footnotesize
\setlength{\tabcolsep}{6.5pt}
\begin{tabular}{@{}lcccc@{}}
\toprule
Solid & 3D Interstitial & 3D Smooth & $|T_s^{\lieb} - T_s^{\mathrm{PBE}}|$ & $|E_g^{\ks} - E_g^{\mathrm{PBE}}|$ \\
      & MAE (mHa)       & MAE (mHa) & (meV/atom)                           & (meV) \\
\midrule
Si           & 1.47 &  6.98 & 0.06 & 12.5 \\
MgO          & 3.85 & 14.02 & 0.28 &  8.8 \\
Al           & 2.67 & 12.64 & 0.04 & ---  \\
Ni (FM)      & 1.92 & 18.71 & 1.09 & ---  \\
NiO (AFM-II) & 3.45 & 16.37 & 0.62 &  4.9 \\
\bottomrule
\end{tabular}

\vspace{2pt}
\raggedright\footnotesize
\textsuperscript{\emph{a}}For spin-polarized solids (FM Ni and AFM-II NiO), potential MAEs are averaged over both spin channels after aligning the mean interstitial potential; for FM Ni, the inverted magnetic moment matches exact PBE ($0.6546$ versus $0.6545\,\mu_{\mathrm{B}}$).
\end{table}

\FloatBarrier
\section{Kinetic-Energy Convergence and Electronic Entropies}
\label{sec:s_ke}

\begin{figure}[htbp]
  \centering
  \includegraphics[width=0.92\textwidth]{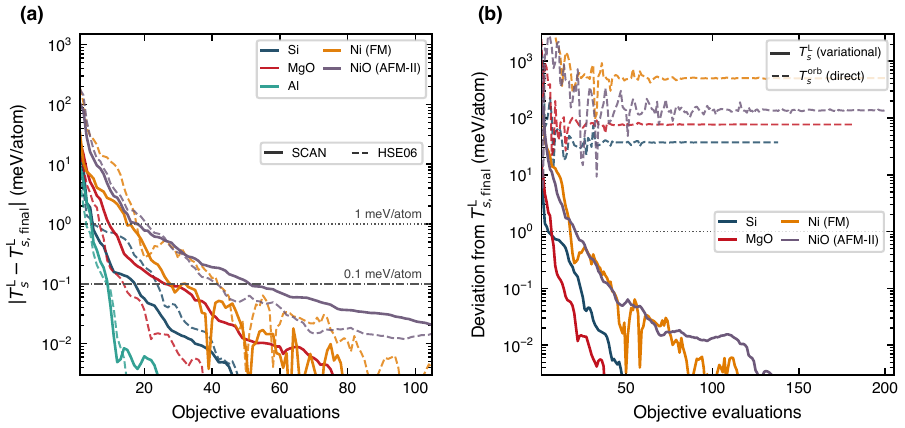}
  \caption{(a) Convergence of the variational kinetic-energy estimator
  $|T_s^{\lieb} - T_{s,\mathrm{final}}^{\lieb}|$ (meV/atom) versus accepted
  objective evaluations for all five solids using SCAN (solid) and HSE06
  (dashed) targets; horizontal lines mark $1$ and $0.1\text{ meV/atom}$.
  (b) Comparison of variational $T_s^{\lieb}$ (solid) against direct orbital
  evaluation $T_s^{\orb}$ (dashed) for four representative HSE06 inversions,
  demonstrating the persistent first-order density-residual error in
  $T_s^{\orb}$.}
  \label{fig:s_ke_conv}
\end{figure}

Figure~\ref{fig:s_ke_conv} compares the convergence of the variational
kinetic-energy estimator $T_s^{\lieb}$ with direct orbital evaluation
$T_s^{\orb}$ across objective evaluations, directly illustrating the
$\mathcal{O}(\|\delta n\|^2)$ versus $\mathcal{O}(\|\delta n\|)$ error scaling
discussed in Sections~\ref{sec:wy} and~\ref{sec:gaps_ke} of the main text.
Table~\ref{tbl:s_ke_full} provides the complete per-atom kinetic energies,
electronic entropies, and evaluation counts required for $T_s^{\lieb}$ to
converge within $1$ and $0.1\text{ meV/atom}$.

\begin{table}[htbp]
\caption{Complete Kinetic-Energy, Electronic-Entropy, and Convergence-Milestone Summary across All 15 Benchmark Inversions\textsuperscript{\emph{a}}}
\label{tbl:s_ke_full}
\centering
\scriptsize
\setlength{\tabcolsep}{3.5pt}
\begin{tabular}{@{}llcccccccc@{}}
\toprule
Solid & Target & $T_s^{\mathrm{tgt}}$ & $T_s^{\lieb}$ & $|T_s^{\orb} - T_s^{\lieb}|$ & $-T_{\mathrm{e}} S^{\ks}$ & $\Delta T_s$ & $\Delta A_s$ & $N_{1\text{ meV}}$ & $N_{0.1\text{ meV}}$ \\
      &        & (eV/atom) & (eV/atom) & (meV/atom) & (meV/atom) & (meV/atom) & (meV/atom) & & \\
\midrule
Si           & PBE   &  7.7558 &  7.7558 &  15.38 &   0.00 &  $+0.06$ & ---      &  4 &  9 \\
Si           & SCAN  &  5.3835 &  5.3784 &  27.25 &   0.00 &  $+5.13$ & ---      &  5 & 18 \\
Si           & HSE06 &  6.2771 &  6.2721 &  37.23 &   0.00 &  $+5.01$ & ---      &  5 & 24 \\
MgO          & PBE   &  6.2396 &  6.2393 &  15.34 &   0.00 &  $+0.28$ & ---      &  8 & 14 \\
MgO          & SCAN  &  9.1150 &  9.1101 &  26.81 &   0.00 &  $+4.90$ & ---      & 10 & 27 \\
MgO          & HSE06 &  7.1953 &  7.1905 &  76.95 &   0.00 &  $+4.87$ & ---      &  7 & 14 \\
Al           & PBE   &  3.5319 &  3.5318 &  20.16 & $-12.71$ & $+0.04$ & $+0.04$ &  3 &  6 \\
Al           & SCAN  &  1.9886 &  1.9839 & $<0.01$& $-13.14$ & $+4.67$ & $+4.72$ &  5 & 10 \\
Al           & HSE06 &  1.9696 &  1.9699 &  22.75 & $-12.88$ & $-0.29$ & $+1.24$ &  3 &  9 \\
Ni (FM)      & PBE   &  6.3693 &  6.3682 &  65.85 & $-52.24$ & $+1.09$ & $+1.09$ & 10 & 12 \\
Ni (FM)      & SCAN  & 13.4682 & 13.4677 &  51.29 & $-36.07$ & $+0.55$ & $+2.50$ & 15 & 28 \\
Ni (FM)      & HSE06 & 10.3402 & 10.3395 & 503.20 & $-32.23$ & $+0.68$ & $+10.91$& 18 & 42 \\
NiO (AFM-II) & PBE   & 12.7744 & 12.7738 &  30.95 &   0.00 &  $+0.62$ & ---      & 12 & 34 \\
NiO (AFM-II) & SCAN  & 18.3030 & 18.2884 &  21.52 &   0.00 & $+14.63$ & ---      & 19 & 52 \\
NiO (AFM-II) & HSE06 & 15.4929 & 15.4860 & 138.73 &   0.00 &  $+6.96$ & ---      & 21 & 42 \\
\bottomrule
\end{tabular}

\vspace{2pt}
\raggedright\footnotesize
\textsuperscript{\emph{a}}$T_s^{\mathrm{tgt}}$ and $T_s^{\lieb}$ denote valence PAW kinetic energies (excluding the constant frozen-core contribution $K_c^a$, which cancels identically in all differences). $N_{1\text{ meV}}$ and $N_{0.1\text{ meV}}$ are the first objective evaluations at which $|T_s^{\lieb} - T_{s,\mathrm{final}}^{\lieb}|$ falls below $1$ and $0.1\text{ meV/atom}$, respectively.
\end{table}

\FloatBarrier
\section{Fermi-Level Alignment and HSE06 Band Structure of FM fcc Ni}
\label{sec:s_ni}

Table~\ref{tbl:s_ni_align} compares fixed-magnetization inversions (fixing
$N_{\uparrow}$ and $N_{\downarrow}$ separately) against common-Fermi-level
inversions ($\mu_{\uparrow} = \mu_{\downarrow} = E_{\mathrm{F}}$) for FM fcc Ni.
Although both modes yield identical density errors $\mathcal{E}_1$ and
variational kinetic energies $T_s^{\lieb}$, fixing $N_{\uparrow}$ and
$N_{\downarrow}$ leaves the relative additive constant between $u_{\uparrow}$
and $u_{\downarrow}$ undetermined and produces artificial Fermi-level
splittings of $-36.0$ (PBE), $-91.9$ (SCAN), and $+39.9\text{ meV}$ (HSE06).
Enforcing a common Fermi level removes this splitting completely while
reproducing the target magnetic moments to $10^{-4}\,\mu_{\mathrm{B}}$.

\begin{figure}[htbp]
  \centering
  \includegraphics[width=0.68\textwidth]{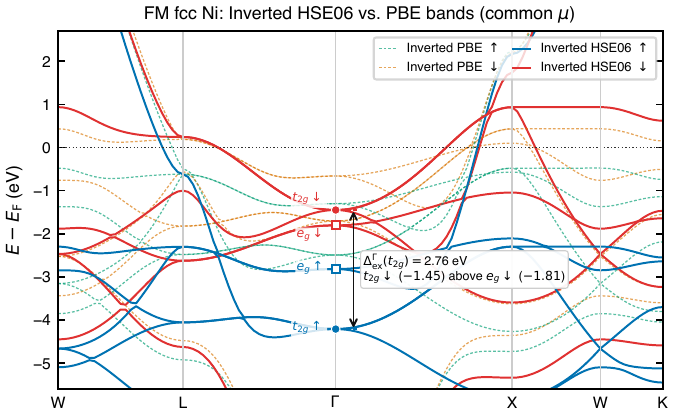}
  \caption{Spin-resolved electronic band structure of FM fcc Ni obtained from
  the inverted HSE06 KS potential (solid blue: spin $\uparrow$; solid red: spin
  $\downarrow$) with a common Fermi level ($\mu_\uparrow = \mu_\downarrow =
  E_{\mathrm{F}}$), compared against inverted PBE bands (dashed green/amber).
  Filled circles and open squares mark the $\Gamma$-point $t_{2g}$ (3-fold
  degenerate) and $e_g$ (2-fold degenerate) HSE06 levels, respectively,
  illustrating both the $2.76\text{ eV}$ $t_{2g}$ exchange splitting and the
  inversion of the minority-spin $e_g\downarrow$ ($-1.81\text{ eV}$) and
  $t_{2g}\downarrow$ ($-1.45\text{ eV}$) states.}
  \label{fig:s_ni_hse06}
\end{figure}

Table~\ref{tbl:s_ni_gamma} lists the exact $\Gamma$-point $3d$ ($t_{2g}$ and
$e_g$) eigenvalues obtained from the inverted common-Fermi-level potentials for
PBE, SCAN, and HSE06, and Figure~\ref{fig:s_ni_hse06} displays the inverted
HSE06 spin-resolved band structure (omitted from Figure~\ref{fig:bands}(d) of
the main text for visual clarity), explicitly showing the minority-spin
$e_g$/$t_{2g}$ level inversion and the $2.76\text{ eV}$ $\Gamma$-point $t_{2g}$
exchange splitting.

\begin{table}[htbp]
\caption{Fixed-Magnetization versus Common-Fermi-Level Inversions for FM fcc Ni}
\label{tbl:s_ni_align}
\centering
\scriptsize
\setlength{\tabcolsep}{5.5pt}
\begin{tabular}{@{}llcccccc@{}}
\toprule
Target & Mode & $\mu_{\uparrow}$ (eV) & $\mu_{\downarrow}$ (eV) & $\mu_{\uparrow} - \mu_{\downarrow}$ (meV) & $M$ ($\mu_{\mathrm{B}}$) & $\mathcal{E}_1$ ($\times 10^{-5}$) & $T_s^{\lieb}$ (eV/atom) \\
\midrule
PBE   & Fixed $N_\sigma$ & 8.0293 & 8.0652 & $-36.0$ & 0.6545 &  5.61 &  6.36821 \\
PBE   & Common $\mu$     & 8.0473 & 8.0473 &    0.0  & 0.6546 &  5.60 &  6.36821 \\
SCAN  & Fixed $N_\sigma$ & 8.6404 & 8.7323 & $-91.9$ & 0.7736 & 30.95 & 13.46768 \\
SCAN  & Common $\mu$     & 8.6863 & 8.6863 &    0.0  & 0.7736 & 30.93 & 13.46768 \\
HSE06 & Fixed $N_\sigma$ & 9.0927 & 9.0528 & $+39.9$ & 0.9258 & 52.73 & 10.33951 \\
HSE06 & Common $\mu$     & 9.0728 & 9.0728 &    0.0  & 0.9258 & 52.72 & 10.33951 \\
\bottomrule
\end{tabular}
\end{table}

\begin{table}[htbp]
\caption{$\Gamma$-Point $3d$ Eigenvalues ($E - E_{\mathrm{F}}$, in eV) and $t_{2g}$ Exchange Splitting $\Delta_{\mathrm{ex}}^{\Gamma}(t_{2g})$ of FM fcc Ni from Inverted Common-Fermi-Level KS Potentials}
\label{tbl:s_ni_gamma}
\centering
\small
\setlength{\tabcolsep}{7pt}
\begin{tabular}{@{}lccccc@{}}
\toprule
Target & $t_{2g}\uparrow$ & $e_g\uparrow$ & $t_{2g}\downarrow$ & $e_g\downarrow$ & $\Delta_{\mathrm{ex}}^{\Gamma}(t_{2g})$ \\
\midrule
PBE   & $-2.49$ & $-1.30$ & $-1.71$ & $-0.66$ & 0.79 \\
SCAN  & $-3.01$ & $-1.72$ & $-1.53$ & $-0.98$ & 1.48 \\
HSE06 & $-4.21$ & $-2.82$ & $-1.45$ & $-1.81$ & 2.76 \\
\bottomrule
\end{tabular}
\end{table}

\FloatBarrier
\section{Regularization Comparison and Sensitivity Analysis}
\label{sec:s_reg}

Table~\ref{tbl:s_reg} quantifies the effect of high-wavevector Sobolev
regularization on rocksalt MgO (HSE06), diamond Si (HSE06), and known-potential
diamond Si (PBE), corresponding to Figure~\ref{fig:regularization} of the main
text. Introducing global $H^1$ regularization
($\lambda_1 = 10^{-6}\text{ Ha}^{-1}\text{Bohr}^{-1}$) reduces the
intra-sphere curvature root-mean-square (RMS) along the symmetry path by an
order of magnitude, and adding the sphere-localized $H^2$ term
($\lambda_2 = 10^{-8}\text{ Ha}^{-1}\text{Bohr}$) reduces it a further
$2.5$--$3.5\times$ while changing $T_s^{\lieb}$ by $< 1\text{ meV/atom}$ and
$E_g^{\ks}$ by $< 0.02\text{ eV}$.

We also tested reducing $(\lambda_1, \lambda_2)$ via warm-started annealing
($10\times$ and $20\times$ lower weights) as well as two-step proximal Tikhonov
regularization on five representative cases (Si PBE, Si HSE06, MgO HSE06, FM Ni
SCAN, and FM Ni HSE06). Although weaker regularization further lowers
$\mathcal{E}_1$ (e.g., from $30.9 \times 10^{-5}$ to $7.5 \times 10^{-5}$ in FM
Ni SCAN), it consistently reintroduces intra-sphere oscillations ($2$--$8\times$
higher curvature RMS across Si, MgO, and Ni) and degrades the known-potential
Si PBE recovery (3D interstitial MAE rising from $1.47$ to $1.80$--$2.23\text{
mHa}$ and 3D smooth MAE rising from $6.98$ to $7.60$--$8.95\text{ mHa}$),
confirming that the fixed $(\lambda_1, \lambda_2) = (10^{-6}, 10^{-8})$ setting
lies near the optimal L-curve balance.

\begin{table}[htbp]
\caption{Quantitative Regularization Comparison on MgO (HSE06), Si (HSE06), and Known-Potential Si (PBE)\textsuperscript{\emph{a}}}
\label{tbl:s_reg}
\centering
\scriptsize
\setlength{\tabcolsep}{5pt}
\begin{tabular}{@{}llcccccc@{}}
\toprule
System & Regularization & $\mathcal{E}_1$ ($\times 10^{-5}$) & Intra-sphere curv. & $T_s^{\lieb}$ & $E_g^{\ks}$ & 3D Int. MAE & 3D Smooth MAE \\
       &                &                                    & RMS ($\text{Ha/Bohr}^2$) & (eV/atom) & (eV) & (mHa) & (mHa) \\
\midrule
MgO (HSE06) & Unregularized       &  2.79 & 646.6 & 7.19219 & 5.24 & ---  & ---   \\
MgO (HSE06) & $H^1$ only          & 16.43 &  23.5 & 7.19119 & 5.18 & ---  & ---   \\
MgO (HSE06) & $H^1 + w H^2$       & 21.69 &   6.6 & 7.19045 & 5.16 & ---  & ---   \\
\addlinespace
Si (HSE06)  & Unregularized       &  4.59 & 297.9 & 6.27411 & 0.83 & ---  & ---   \\
Si (HSE06)  & $H^1$ only          & 24.23 &  20.7 & 6.27250 & 0.73 & ---  & ---   \\
Si (HSE06)  & $H^1 + w H^2$       & 26.30 &   8.3 & 6.27207 & 0.72 & ---  & ---   \\
\addlinespace
Si (PBE)    & Unregularized       &  1.30 &  73.5 & 7.75583 & 0.58 & 5.35 & 17.81 \\
Si (PBE)    & $H^1$ only          &  8.76 &  11.0 & 7.75579 & 0.57 & 0.73 &  7.32 \\
Si (PBE)    & $H^1 + w H^2$       & 16.51 &   6.2 & 7.75578 & 0.57 & 1.47 &  6.98 \\
\bottomrule
\end{tabular}

\vspace{2pt}
\raggedright\footnotesize
\textsuperscript{\emph{a}}Intra-sphere curvature RMS is evaluated for $\mathrm{d}^2 u / \mathrm{d} s^2$ inside the augmentation spheres along the closed cubic-cell path $A(0,0,0) \to B(0,0,1) \to C(1,1,1) \to A(0,0,0)$. Exact target PBE values for Si are $T_s^{\mathrm{PBE}} = 7.75584\text{ eV/atom}$ and $E_g^{\mathrm{PBE}} = 0.58\text{ eV}$.
\end{table}

\end{document}